\documentclass[letterpaper,twocolumn,10pt]{article}
\usepackage{format/usenix-2020-09}
\hypersetup{
  pdftitle={BraidKV: Bandwidth-Demand-Aware KV Cache Placement for Agentic LLM Serving},
  pdfauthor={Qijing Li, Chiheng Lou, Wencong Lin, Hao Wang, Ying Zhang, Kaiqiang Xu, Kai Chen}
}
\usepackage{amssymb}%
\def\frontmatter{%
  \title{\Large \bf BraidKV: Bandwidth-Demand-Aware KV Cache Placement\\
  for Agentic LLM Serving}
\author{\rm
  Qijing Li\textsuperscript{1}\quad
  Chiheng Lou\textsuperscript{2}\quad
  Wencong Lin\textsuperscript{3}\quad
  Hao Wang\textsuperscript{4}\quad
  Ying Zhang\textsuperscript{5}\quad
  Kaiqiang Xu\textsuperscript{1}\quad
  Kai Chen\textsuperscript{1}\\[0.5em]
  \rm \textsuperscript{1}Hong Kong University of Science and Technology\\
  \rm \textsuperscript{2}Peking University\quad
  \textsuperscript{3}Tencent\quad
  \textsuperscript{4}Stevens Institute of Technology\quad
  \textsuperscript{5}Meta
}
   \maketitle
\begin{abstract}
Agentic LLM workloads reuse long, growing contexts across many turns.
Serving systems therefore cache KV tensors in a storage hierarchy of HBM, DRAM, and SSD, and overlap KV loading with prefill computation layer by layer.
To decide which tier holds each KV, existing systems rely on reuse probability, keeping the KV most likely to be reused in the fastest tiers.
We observe that under layerwise overlap, this criterion misses what causes GPU stalls: a lower-tier hit stalls the GPU only when loading falls behind computation, so the KV reused soonest may not need to reside in the fastest tier.

We present \sys, which places KV by how fast each request must load it rather than how soon the KV will be reused.
\sys splits each request's KV blocks across tiers so that their concurrent loading keeps pace with prefill.
It predicts each request's loading-time budget from its tool call, chooses splits with minimal fast-tier occupancy, evicts the blocks that add the least stall under contention, and overlaps eviction with loading so that KV can be stored without replicas.
Across two agentic workloads and three models, \sys reduces GPU stall time by up to 90.7\% and improves mean TTFT by 1.1-5.9$\times$ compared with state-of-the-art systems.
\end{abstract}
 }

\usepackage{format/ising_v1}
\usepackage{tikz}
\usetikzlibrary{arrows.meta,decorations.pathreplacing}
\usepackage{amsmath,amsfonts,mathrsfs,bm}
\usepackage{multirow}
\usepackage{makecell}
\usepackage{subcaption}
\usepackage{graphicx}
\usepackage{refcount}
\usepackage{algorithmicx,algorithm}
\usepackage[noend]{algpseudocode}
\usepackage{comment}
\usepackage{afterpage}
\usepackage{bbding}
\usepackage{pifont}
\usepackage{enumitem}
\setlist[itemize]{itemsep=0.1pt, topsep=0.5em, parsep=0pt}  %
\setlist[enumerate]{itemsep=0.1pt, topsep=0.5em, parsep=0pt}  %
\usepackage{graphicx}
\usepackage{mathtools}
\usepackage{textcomp}
\usepackage[flushleft]{threeparttable}
\usepackage{xcolor}
\usepackage{float}
\usepackage{amsthm}

\usepackage{array}
\usepackage{tabularx}
\usepackage{CJKutf8}

\def\allowappendix{1}

\begin{document}
\frontmatter
\label{counter:body-start}
\section{Introduction}
\label{sec:introduction}
\suppressfloats[t]
\begin{figure}[t]
  \centering
  \begin{tikzpicture}[
      font=\small,
      blk/.style={draw, line width=0.6pt, fill=blue!20, minimum width=0.55cm,
                  minimum height=0.42cm, inner sep=0pt},
      slot/.style={draw=gray!70, dashed, line width=0.5pt, minimum width=0.55cm,
                   minimum height=0.42cm, inner sep=0pt},
      lane/.style={draw=gray!50, rounded corners=2pt, fill=gray!8},
      up/.style={-{Stealth[length=4pt]}, line width=0.8pt},
    ]
    \foreach \y/\name in {1.6/HBM, 0.8/DRAM, 0/SSD} {
      \draw[lane] (0.15,\y-0.3) rectangle (4.25,\y+0.3);
      \node[anchor=east] at (0.1,\y) {\name};
    }
    \node[blk] at (0.5,1.6) {};
    \foreach \i/\y in {1/0.8, 2/0.8, 3/0.8, 4/0, 5/0} {
      \pgfmathsetmacro{\x}{0.5+\i*0.62}
      \node[blk]  at (\x,\y)   {};
      \node[slot] at (\x,1.6) {};
      \draw[up] (\x,\y+0.23) -- (\x,1.37);
    }
    \draw[decorate, decoration={brace, amplitude=4pt}, line width=0.6pt]
      (4.4,1.85) -- (4.4,-0.25);
    \node[anchor=west, align=left, font=\footnotesize] at (4.55,0.8)
      {Loading keeps pace\\with layerwise prefill};
  \end{tikzpicture}
  \vspace{0.5em}
  \captionsetup{labelfont=bf}
  \caption{\sys splits a request's KV across tiers so that its loading keeps pace with prefill.}
  \label{fig:intro-split}
  \vspace{-0.8em}
\end{figure}
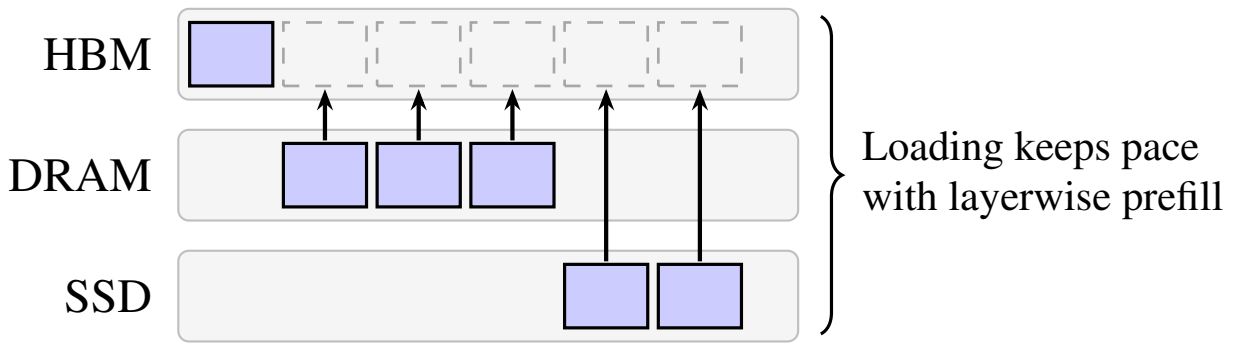

Large language models (LLMs) are increasingly deployed as agents that solve complex tasks, such as software engineering, by interleaving reasoning with external tool calls~\cite{react,toolformer,swe-agent,openhands,claude-code,codex}.
An agentic task unfolds over many turns: in each turn, the model issues a tool call, the tool's response is appended to the context, and the next turn resumes from the accumulated context~\cite{agentic-workload-characteristics,tracelab}.
Consecutive requests therefore share a long and growing prefix, while each turn adds only a few new tokens~\cite{dualpath,strata,agentic-workload-characteristics}.
Serving systems exploit this by caching the key-value (KV) tensors of previous turns, so that the next turn only computes KV for its new tokens~\cite{sglang,mooncake,lmcache}.

The KV cache of many concurrent agent sessions quickly outgrows GPU memory.
Modern serving systems therefore keep it in a storage hierarchy spanning GPU HBM, host DRAM, local SSDs, and remote storage~\cite{sglang,mooncake,lmcache,dualpath}.
When a request reuses KV that resides in a lower tier, the system loads it back into HBM.
To hide this cost, existing systems adopt \emph{layerwise overlap}~\cite{cachedattention,lmcache,strata}, which pipelines loading with computation layer by layer: while the GPU computes one layer, the KV of the next layer is in flight.
To decide which tier holds each KV, existing hierarchical storage policies rely on reuse probability: policies such as LRU (Least-Recently-Used), LFU (Least-Frequently-Used), or history-based prediction keep the KV most likely to be reused in the fastest tiers~\cite{vllm-repo,sglang-repo,kv-cache-in-the-wild,bidaw}.

However, this criterion misses what causes GPU stalls under layerwise overlap: the GPU computes one layer while loading the next layer's KV, so it does not stall if the loading time of each layer's KV is shorter than the computation time of the preceding layer.
Thus, the KV reused soonest does not necessarily to reside in the fastest tier: if its request computes long enough to hide loading from DRAM or SSD, keeping it in HBM brings no benefit and takes space from KV that would otherwise stall the GPU.
On two agentic traces, the loading time not hidden by computation accounts for 23--29\% of total prefill time in current systems (\S\ref{sec:motivation}).
Moreover, better reuse prediction does not close this gap: even Belady's oracle policy, which always evicts the KV with farthest future access, still incurs stalls for 14.1\% of prefill time (\S\ref{sec:eval-e2e}).

In this paper, we present \sys, a KV cache management system that places each request's KV across storage tiers according to its loading bandwidth demand.
Our key insight is that KV placement should be driven by \emph{how fast} each request needs its KV to swap in, rather than \emph{how soon} the KV will be reused.
In other words, storage tiers should be allocated as bandwidth resources rather than ranked as cache levels.
As shown in Figure~\ref{fig:intro-split}, we meet each request's demand with \emph{cross-tier splitting}, which places its KV blocks across tiers: the leading blocks in HBM, the middle blocks in DRAM, and the tail blocks in SSD, where the fraction in each tier sets the request's effective loading bandwidth to form a layerwise pipeline.
Each request thus occupies just enough fast-tier capacity to hide its loading behind computation, leaving the rest to requests with higher demand (\S\ref{sec:motivation}).

This idea traces back to the seminal \emph{informed caching} work at SOSP~'95~\cite{tip}, which showed that a cache need only hold data that cannot be fetched in time to overlap with computation.
Applying it to KV placement, however, raises three challenges (\S\ref{sec:challenges}).
First, \sys must place KV before the next turn is known, yet the bandwidth demand for forming a layerwise pipeline depends on the prefill cost of that turn.
Second, requests compete for the same fast-tier capacity, so their splits cannot be chosen independently.
Third, \sys avoids cross-tier storage replication to save lower-tier capacity, but the resulting write-back can delay KV slot allocation.
\sys addresses these challenges with three techniques:
\begin{itemize}[leftmargin=*, topsep=0.2em, itemsep=0.2em]
    \item \textbf{Tool-aware demand prediction.}
    Because the next turn's new tokens largely consist of the current tool call's response, \sys predicts their length distribution per tool type and derives a loading-time budget that covers the next turn with 95\% probability (\S\ref{sec:safe-prediction}).
    \item \textbf{Two-phase placement.}
    \sys first gives each request the split that meets its loading bandwidth demand with the least fast-tier occupancy, and then, when a tier overflows, evicts the blocks whose demotion adds the least expected GPU stall (\S\ref{sec:blockwise-placement}).
    \item \textbf{Fully-pipelined KV loading.}
    \sys overlaps write-back with KV loading and prefill computation, reducing allocation stalls without cross-tier storage replicas (\S\ref{sec:pipeline}).
\end{itemize}

We implement \sys on top of vLLM~\cite{vllm-repo} and evaluate it on two agentic workloads and three models. Compared with state-of-the-art KV management systems and Belady's oracle policy, \sys improves mean TTFT by 1.1-5.9$\times$ and cuts GPU stall time by up to 90.7\%.
It achieves these gains while serving fewer prompt tokens from higher tiers, showing that matching bandwidth demand matters more than maximizing fast-tier hits.

In summary, our contributions are as follows:
\begin{itemize}[leftmargin=*, topsep=0.2em, itemsep=0.2em]
    \item We show that under layerwise overlap, whether a KV hit stalls the GPU depends on whether its tier meets the request's loading bandwidth demand, and that reuse-based placement, even with oracle knowledge of future requests, leaves substantial GPU stalls.
    \item We design a bandwidth-demand-aware placement policy that predicts each request's demand from its tool call and applies cross-tier splitting to meet that demand with minimal fast-tier occupancy.
    \item We develop fully-pipelined KV loading, which enables replica-free cross-tier storage without putting eviction on the critical path.
\end{itemize}
\section{Background and Motivation}
\label{sec:background}

This section first reviews how LLM inference uses the KV cache (\S\ref{sec:kv-cache}) and how serving systems store it across storage tiers (\S\ref{sec:kv-storage}).
We then show that reuse-based placement leaves GPU stalls under layerwise overlap, which motivates our bandwidth-demand-aware placement (\S\ref{sec:motivation}), and discuss the challenges of realizing it (\S\ref{sec:challenges}).

\subsection{KV Cache in LLM Inference}
\label{sec:kv-cache}

\parab{LLM inference.}
Generative LLMs process an input prompt and generate output tokens autoregressively~\cite{attention-is-all-you-need,gpt3,llama}. These models consist of multiple Transformer layers, each containing a self-attention module and a feed-forward network (FFN). Within each layer, token representations are projected into query ($Q$), key ($K$), and value ($V$) tensors. Each token's query is compared with the keys of itself and preceding tokens to compute attention weights, which are used to aggregate the corresponding values. The results pass through the FFN and subsequent layers to predict the next token.

Because appending new tokens does not change the representations of earlier tokens, their $K$ and $V$ tensors remain unchanged. Serving systems retain these tensors at each layer in a \emph{KV cache} to avoid recomputing them during generation. With KV caching, inference proceeds in two phases: \emph{prefill} processes the prompt tokens in parallel, builds their KV cache, and produces the first output token; \emph{decode} processes one newly generated token at each step, reusing and extending the cache to generate subsequent tokens.

\parab{Diverse attention mechanisms.} In full attention, each query attends to all preceding tokens. To improve efficiency, models also use attention variants that reduce the number of tokens accessed or replace the per-token KV cache with a compact state.
Sparse attention~\cite{deepseek-v32,nsa,quest,qwen38-next} selects a small subset of tokens for each query, while sliding-window attention~\cite{longformer,mistral-7b} restricts each query to a fixed window of recent tokens.
Linear attention~\cite{linear-transformer,gla,gated-deltanet} compresses all preceding tokens into a fixed-size state instead of a per-token KV cache.
Modern LLMs often adopt hybrid architectures that interleave these mechanisms across layers~\cite{gpt-oss,gemma3,qwen3-next,kimi-linear,minimax-m1,qwen38-next}.

\begin{figure}[t]
  \centering
  \includegraphics[width=0.9\columnwidth]{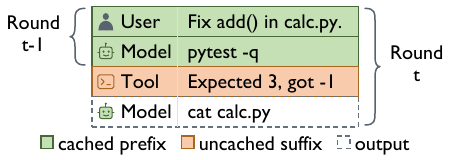}
  \caption{Multi-turn pattern of a coding agent. Context accumulates across rounds, enabling substantial KV reuse.}
  \label{fig:agent-context-reuse}
\end{figure}

\parab{KV reuse in prefill.}
While decoding reuses KV within a request, prefill can reuse KV caches retained from earlier requests if they have an identical input prefix.
The input is then divided into a \emph{cached prefix}, the initial tokens whose KV cache can be reused, and an \emph{uncached suffix}, the remaining tokens whose KV cache must be computed.
In multi-turn agent scenarios, a new request often includes the input and output tokens from previous turns followed by the current input.
Figure~\ref{fig:agent-context-reuse} illustrates this multi-turn pattern with a coding agent. In round $t$, the new tool response forms the uncached suffix, while all previous context forms the reusable prefix.

With a cached prefix, the model computes $Q$, $K$, and $V$ only for the uncached suffix. In full-attention layers, each suffix query attends to the cached prefix and the newly computed KV of suffix tokens up to its own position. Such reuse reduces attention computation from $O(n^2)$ to $O(sn)$, where $n$ is the prompt length and $s$ is the uncached suffix length. The savings are significant when the uncached suffix is short relative to the full prompt, which is common in multi-turn agent scenarios.

\subsection{Hierarchical KV Cache Storage}
\label{sec:kv-storage}

\begin{figure}[t]
  \centering
  \begin{minipage}[t]{0.39\columnwidth}
    \centering
    \includegraphics[width=\linewidth]{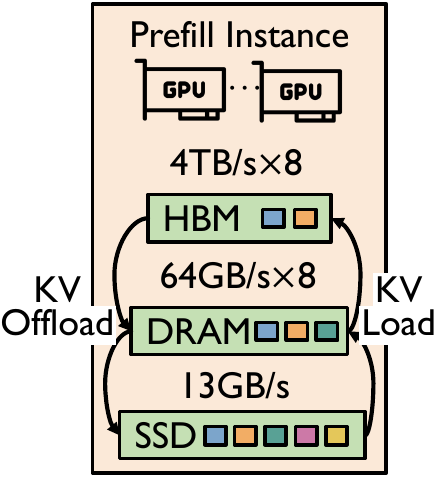}
    \captionsetup{justification=raggedright}
    \caption{Hierarchy KV storage in H20 testbed.}
    \label{fig:kv-offloading}
  \end{minipage}%
  \hfill
  \begin{minipage}[t]{0.59\columnwidth}
    \centering
    \includegraphics[width=\linewidth]{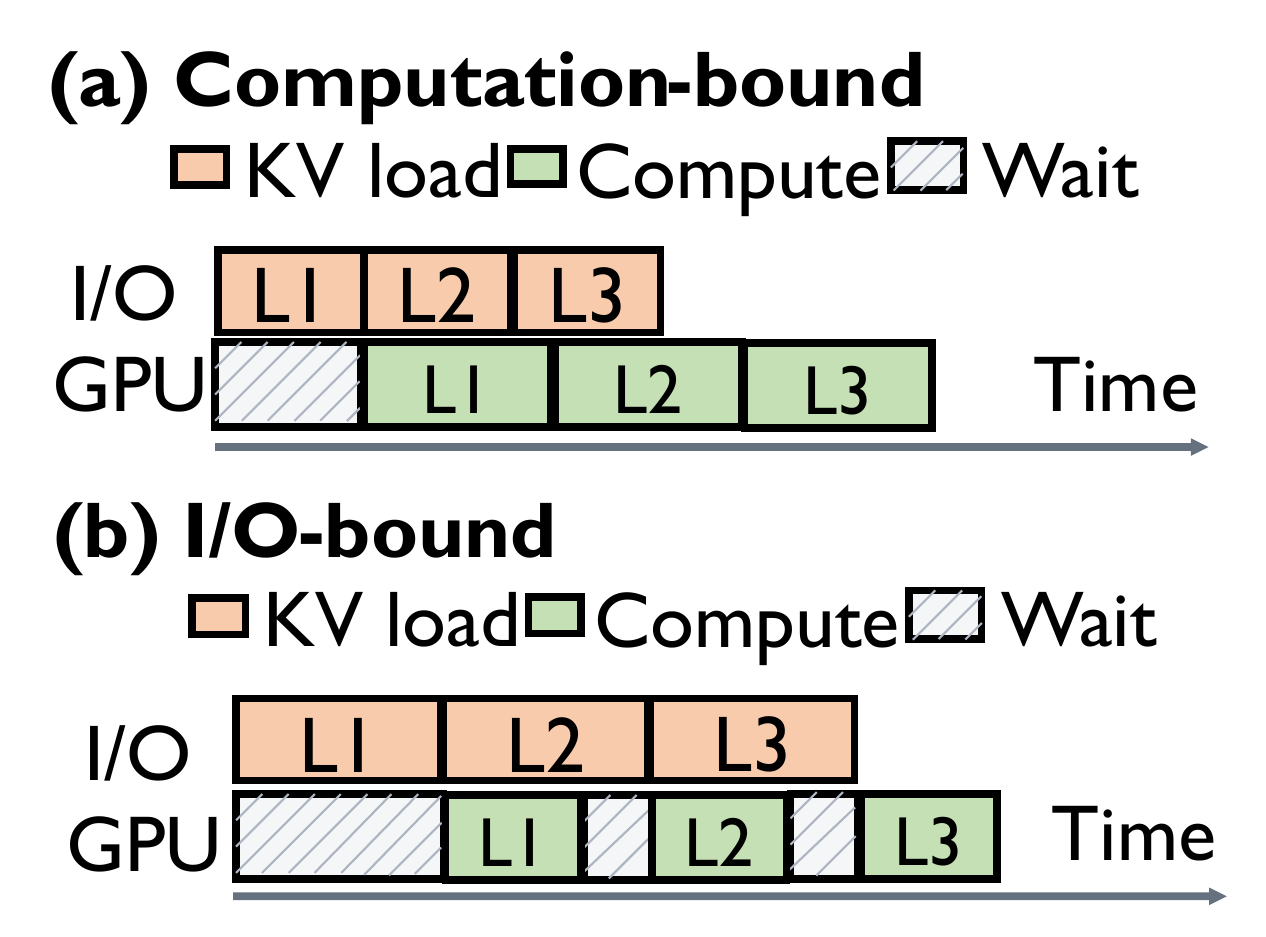}
    \caption{Layerwise KV loading to reduce KV restoration overhead.}
    \label{fig:layerwise-loading}
  \end{minipage}
\end{figure}

\parab{KV cache storage architecture.}
For most attention mechanisms, KV cache size grows linearly with the number of cached tokens and can quickly exceed GPU memory capacity. Existing systems extend this capacity by offloading KV blocks from GPU HBM to CPU DRAM and SSDs, forming a hierarchical KV cache storage system~\cite{vllm-repo,sglang-repo,lmcache,mooncake}.
As shown in Figure~\ref{fig:kv-offloading}, the KV cache is originally generated in GPU memory and then offloaded to lower storage tiers.
To reuse an offloaded prefix, its KV blocks must be restored to HBM before the corresponding attention computation.

\parab{Overlapping loading and computation.}
To reduce KV restoration overhead, existing systems pipeline per-layer KV loading with computation~\cite{cachedattention,lmcache,strata}. As shown in Figure~\ref{fig:layerwise-loading},
once the first layer's KV is available, the GPU starts computation while KV loading continues for subsequent layers.
When loading keeps pace with computation, the pipeline avoids inter-layer stalls (Figure~\ref{fig:layerwise-loading}(a)); otherwise, the GPU stalls to wait for KV of each layer (Figure~\ref{fig:layerwise-loading}(b)).

\parab{KV cache placement.} Hierarchical KV cache storage systems usually adopt reuse-probability-based KV cache placement.
For example, state-of-the-art serving frameworks vLLM and SGLang~\cite{vllm-repo,sglang-repo} use LRU eviction policy, which retains recently used KV blocks in GPU memory. This policy assumes that recently accessed blocks are more likely to be reused in the near future. Other systems~\cite{sglang-repo,kv-cache-in-the-wild,bidaw} also consider access frequency and workload patterns to estimate future reuse and guide eviction.

\newlength{\motivationplotheight}
\begin{figure*}[t]
  \centering
  \setlength{\motivationplotheight}{0.24\textwidth}
  \begin{minipage}[t]{0.28\textwidth}
    \centering
    \includegraphics[height=\motivationplotheight]{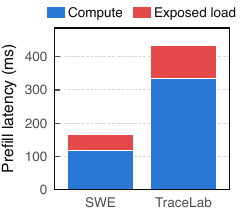}
    \caption{TTFT breakdown with computation and exposed load time.}
    \label{fig:motivation-exposed-load}
  \end{minipage}%
  \hfill
  \begin{minipage}[t]{0.42\textwidth}
    \centering
    \includegraphics[height=\motivationplotheight]{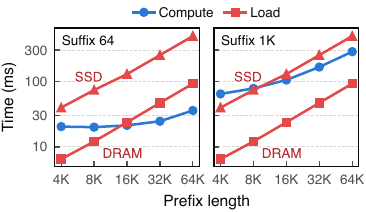}
    \caption{Computation and KV loading time across prefix lengths, with suffix lengths of 64 and 1K tokens.}
    \label{fig:motivation-compute-vs-load}
  \end{minipage}%
  \hfill
  \begin{minipage}[t]{0.26\textwidth}
    \centering
    \includegraphics[height=\motivationplotheight]{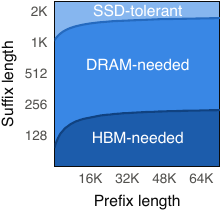}
    \captionsetup{justification=raggedright}
    \caption{Storage demand across prefix and suffix lengths.}
    \label{fig:motivation-model-safe-boundary}
  \end{minipage}
\end{figure*}

\subsection{Motivation}
\label{sec:motivation}

\parab{GPU stalls for I/O.}
In agentic serving, requests usually have long cached prefixes and few new tokens~\cite{dualpath,strata,agentic-workload-characteristics}.
In this scenario, we observe that GPUs often stall while waiting for KV even with layerwise loading.
To quantify this waiting time, we replay two agentic traces, SWE~\cite{swe-smith,swe-smith-trajectories} and TraceLab~\cite{tracelab}, on an H20 server running Qwen3-30B~\cite{qwen3-30b-instruct-2507} with vLLM. We measure the \emph{exposed load time}, i.e., the KV loading time that is not hidden by computation, which directly causes GPU I/O waiting.
As shown in Figure~\ref{fig:motivation-exposed-load}, the exposed load time can be 30\%-41\% of computation time, and 23\%-29\% of total prefill time, leading to significant TTFT degradation.

Moreover, this kind of GPU stall cannot be fully eliminated in current systems because (1) KV cache hits in lower-tier storage are inevitable since fast-tier capacity is limited, and (2) computation time cannot always cover loading latency when accessing lower tiers, especially for requests with long prefixes and short suffixes, resulting in pipeline bubbles as shown in Figure~\ref{fig:layerwise-loading}(b).

\parab{Observation: bandwidth demand variation.}
We observe that with layerwise KV cache loading, the bandwidth demand varies across requests.
Figure~\ref{fig:motivation-compute-vs-load} shows the compute and KV loading times of requests with different prefix and suffix lengths when deploying Qwen3-30B on H20. The prefix load time is measured with two source storage tiers: DRAM and SSD.
The results show that loading time scales linearly with prefix length, while compute time is affected by both prefix and suffix lengths.
With a 1K-token suffix, requests are already able to hide most loading latency behind computation wherever their KV cache is stored.
However, for requests with a suffix of 64 and a prefix larger than 16K, placing prefix KV in DRAM or SSD can lead to extra loading overhead.

Based on their loading bandwidth demands, we classify requests into three categories.
\emph{HBM-needed} requests require bandwidth higher than the DRAM-to-GPU link can provide.
\emph{DRAM-needed} requests require bandwidth higher than SSD but within the DRAM-to-GPU link.
\emph{SSD-tolerant} requests have enough computation to hide loading latency from SSD.

Figure~\ref{fig:motivation-model-safe-boundary} shows the boundaries between these categories across different prefix and suffix lengths under measurements.
A tier is sufficient if loading KV from it increases prefill latency by less than 5\% compared with keeping all KV in HBM.
For a given prefix length, increasing the suffix provides more computation to hide loading, reducing the required bandwidth.
Below 16K prefix tokens, a longer prefix requires a longer suffix to hide loading, so the boundaries rise.
Beyond 16K, they rise more slowly because both computation and loading time scale approximately linearly with prefix length.

\parab{Opportunity: bandwidth-demand-aware KV cache placement.}
Motivated by this variation, we propose \emph{bandwidth-demand-aware KV cache placement}. Given a request's computation time and KV loading volume, we can derive the effective loading bandwidth needed to overlap with its computation. We aim to ensure that the actual loading bandwidth of each request matches the value that it requires.

Specifically, we split the KV cache of each request across different storage tiers, and tune the effective loading bandwidth by varying the fraction of its KV placed in each storage tier.
In this way, each request is allocated exactly the bandwidth resources it needs to hide loading overhead, reducing overall GPU stalls under limited fast storage capacity.

\begin{figure}[t]
  \centering
  \includegraphics[width=\columnwidth]{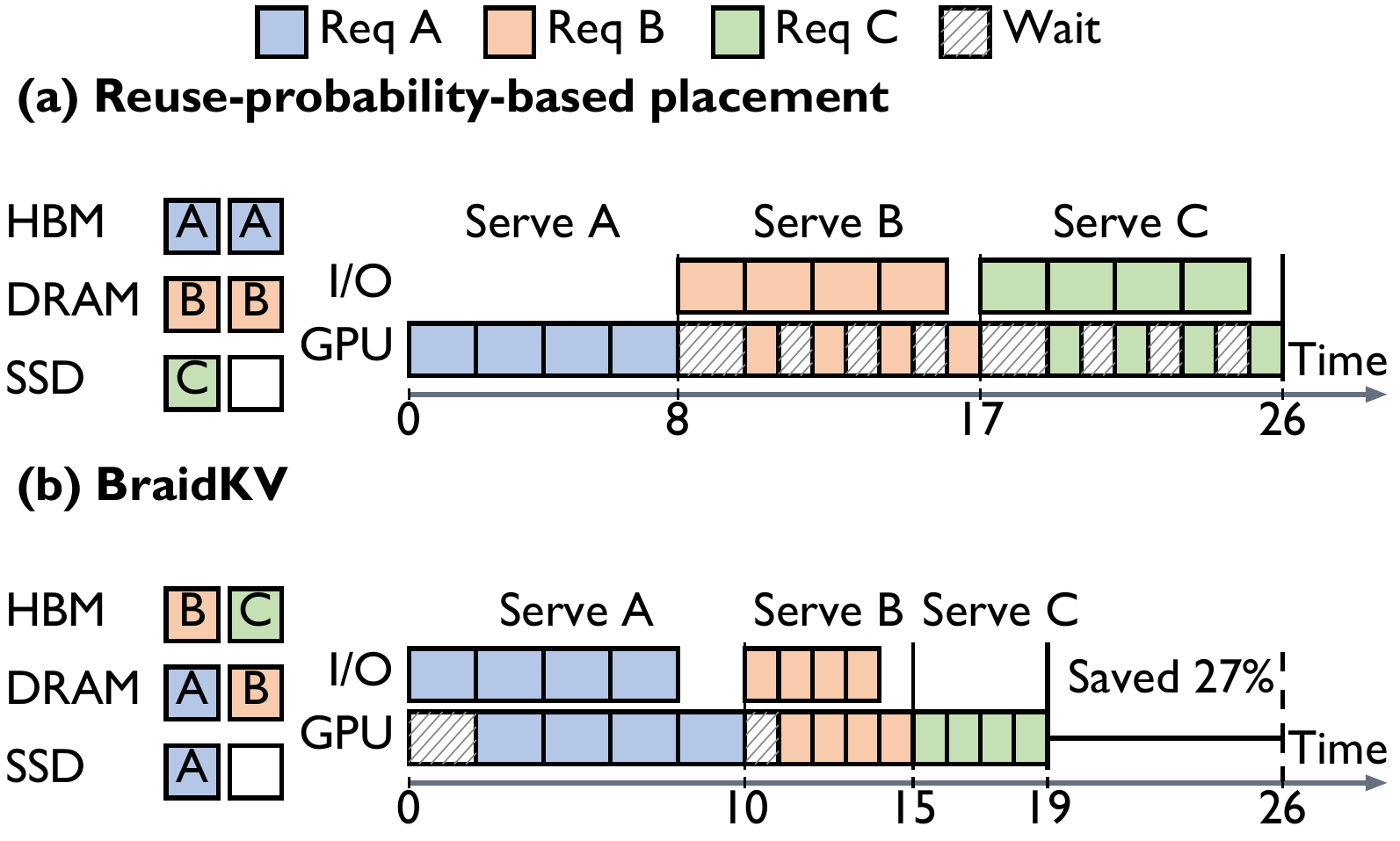}
  \caption{\sys reduces GPU stalls and serving time. Each tier has two KV slots and requests (A, B, C) reuse (2, 2, 1) blocks with per-layer compute times of (2, 1, 1) units. Per-layer block transfers take 1 time unit from DRAM to HBM and 2 units from SSD to DRAM, with ideal pipelining.}
  \label{fig:kvpilot-vs-lru}
\end{figure}

Figure~\ref{fig:kvpilot-vs-lru} illustrates the basic idea of \sys.
Consider three requests served in order $A$, $B$, and $C$.
In Figure~\ref{fig:kvpilot-vs-lru}(a), reuse-probability-based placement prioritizes soon-to-be-reused KV in higher tiers without considering loading bandwidth demand.
$A$ occupies HBM even though it can tolerate slower loading, while $B$ and $C$ suffer from GPU stalls.
In contrast, \sys places KV according to each request's bandwidth demand (Figure~\ref{fig:kvpilot-vs-lru}(b)).
By splitting each request's KV blocks across tiers, \sys reserves fast-tier capacity for blocks that need it, allowing more requests to meet their bandwidth demands.
In \sys, all three requests execute without inter-layer loading stalls, reducing total serving time.
Although in \sys $A$ incurs a first-layer pipeline bubble, this cost can be ignored in actual deployment as modern LLMs typically have dozens of layers.

 \subsection{Challenges}
\label{sec:challenges}

Although bandwidth-demand-aware KV cache placement is promising, we find three key challenges that prevent it from realizing its full potential.

\parab{Challenge \#1: KV loading bandwidth demand is unknown at placement time.}
When a request finishes, the system must choose the storage tier allocation for the KV cache left by that request.
At this time, the system knows the KV size, so that it can infer the loading overhead when placing the KV cache in different storage tiers.
However, the system does not know how many new input tokens the next-turn request will add.
For the same cached prefix, more new tokens take more time to prefill, giving the system more time to hide KV loading.
The same KV may therefore have different bandwidth demands.

Waiting until the next-turn request arrives to choose the tiers for the KV is too late. If the KV is in tiers with insufficient bandwidth, there may be no time to move it to faster tiers without delaying prefill. If the KV is kept in faster tiers than necessary, it has occupied the scarce capacity throughout the inter-turn interval, leading to significant capacity wastage.
The system therefore needs to choose an appropriate placement for the KV before the next-turn request arrives.

\parab{Challenge \#2: Finding the optimal cross-tier KV cache placement across requests is difficult.}
Even when a request's required loading bandwidth is known, many cross-tier placement schemes can satisfy it.
For example, as HBM-resident KV blocks incur no loading overhead, increasing a request's HBM footprint lowers its loading time and raises its effective loading bandwidth.
This headroom may allow the system to demote some of the request's DRAM-resident blocks to SSD while still overlapping KV loading with prefill computation.
Conversely, allocating less HBM may require retaining more blocks in DRAM to maintain the same effective bandwidth.

Across concurrent requests, these per-request placement choices are tightly coupled by finite tier capacities.
Allocating extra HBM or DRAM space to one request directly restricts the feasible splits available to others.
Moreover, when aggregate demand exceeds fast-tier capacity, some blocks must be evicted to slower tiers and risk GPU stalls on future reuse.
Therefore, choosing each request's split and selecting eviction victims under contention requires careful consideration to minimize overall swap-in penalties.

\parab{Challenge \#3: Avoiding allocation blocking under replica-free storage.}
Cross-tier splitting allocates storage capacity according to KV's bandwidth demand. To prevent replicas of higher-tier KV from occupying lower-tier capacity that could serve other requests, \sys adopts an \emph{exclusive} storage hierarchy.
By contrast, existing systems adopt inclusive, write-through storage that duplicates upper-tier blocks into lower tiers~\cite{vllm-repo,sglang-repo,lmcache,mooncake}. For example, when deploying DeepSeek-V4.1-Flash on NVIDIA GB300, the prefill HBM KV space is 160~GB and DRAM space is 340~GB~\cite{vllm-recipe-dsv41-flash}; thus, such replicas can consume 47\% of DRAM.
This overhead shrinks effective storage capacity, forcing KV into slower tiers and undermining the benefits of cross-tier splitting.

However, exclusive storage may directly increase request latency when GPU HBM is full.
To serve an incoming request, the system must allocate HBM KV slots both to load its cached prefix from lower tiers and to store newly generated KV blocks.
When free HBM slots are insufficient, the allocator selects resident KV blocks as eviction victims.
Because victim blocks lack lower-tier copies, overwriting them immediately would lose the cached KV and trigger costly recomputation later.
A naive allocator thus waits for their write-back to finish before reusing victim slots, putting eviction on the allocation critical path and inflating request TTFT.

Lazy offloading~\cite{vllm-repo} utilizes the write-back policy with a proactive eviction to achieve a tradeoff between replicas and allocation blocking. Specifically, it preserves a replica of the KV cache that is predicted to be evicted next.
However, the replication window is hard to determine:
if the window is too large, replicas of blocks soon occupy lower-tier capacity and lead to wastage.
If the window is too small, a long new request can exhaust the HBM slots that have replicas which can be reclaimed immediately. After exhaustion, the new request has to wait for KV write-back.

\section{Design}
\label{sec:design}

\subsection{Overview}
\label{sec:design-overview}

\begin{figure}[t]
  \centering
  \includegraphics[width=0.8\columnwidth]{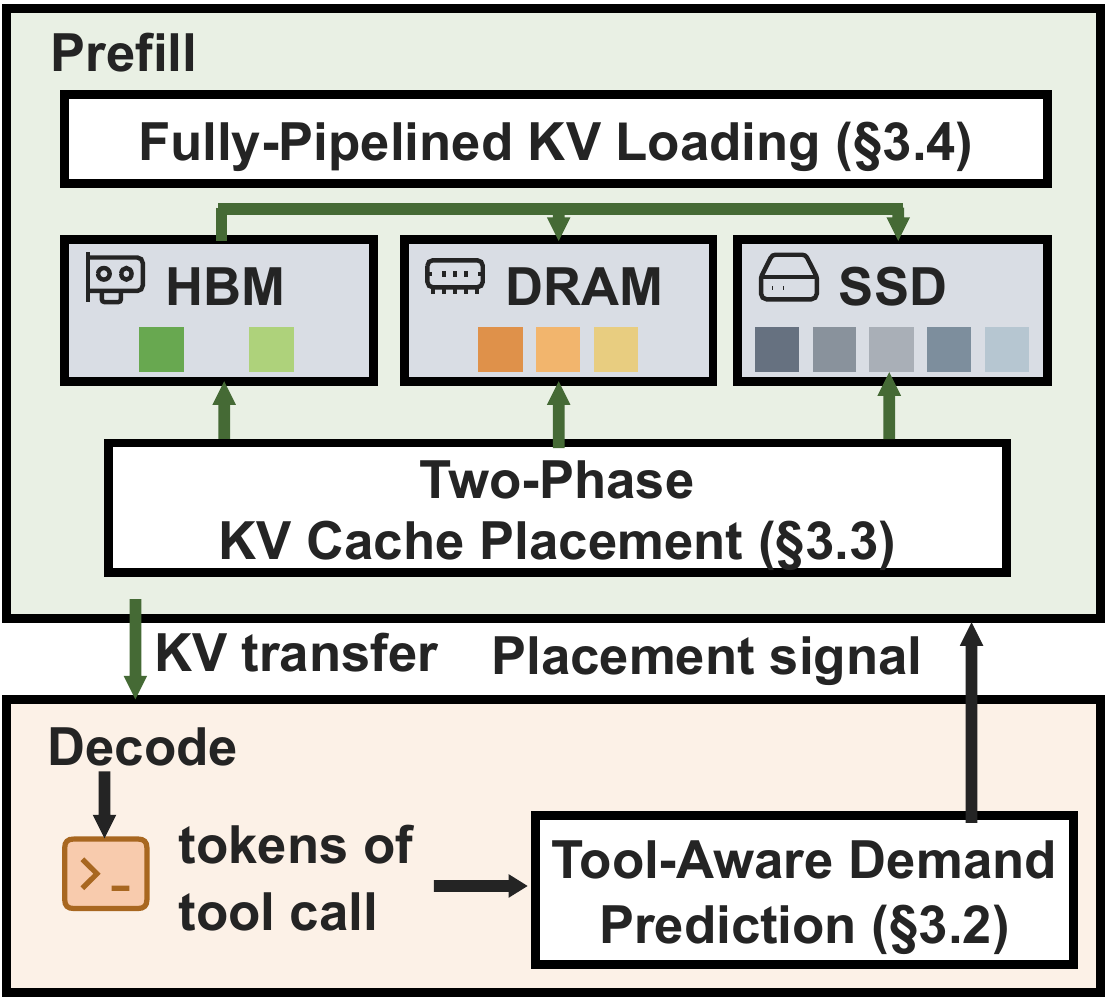}
  \caption{\sys architecture overview.}
  \label{fig:kvpilot-overview}
\end{figure}

Figure~\ref{fig:kvpilot-overview} presents the overview of \sys, a bandwidth-demand-aware KV cache management system.
For ease of exposition, we present \sys under prefill-decode disaggregation~\cite{distserve}, although \sys applies equally to colocated deployments.
Upon decode completion, \sys extracts the tool-call type from the generated tokens and predicts the KV loading bandwidth demand for the next turn (Section~\ref{sec:safe-prediction}).
It then sends a placement signal carrying the demand to the prefill worker, which splits the request's KV blocks across tiers to meet its bandwidth requirement (Section~\ref{sec:blockwise-placement}).
When the next-turn request arrives, it loads its KV to the GPU and may asynchronously evict low-priority blocks to lower tiers (Section~\ref{sec:pipeline}).

\subsection{Tool-Aware Demand Prediction}
\label{sec:safe-prediction}

\begin{figure}[t]
  \centering
  \includegraphics[width=\columnwidth]{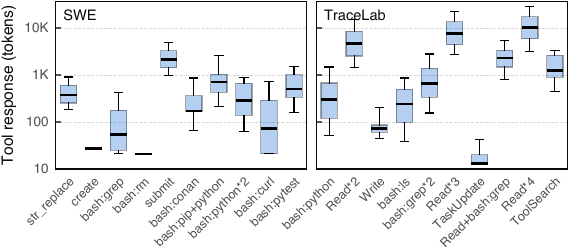}
  \caption{The distribution of tool-response lengths in SWE and TraceLab. Each trace shows the 10 most frequent types.}
  \label{fig:tool-response-by-type}
\end{figure}

\sys predicts the loading bandwidth demand for each request's KV cache to guide KV placement.
Specifically, we exploit two properties of agentic serving.
First, most KV cache reuse happens within the same session~\cite{cachedattention,pensieve,bidaw}.
In each turn, the agent reads LLM responses, executes tool calls, and appends the output to the current context.
This creates a prefix cache hit in the next LLM generation turn,
where the tool call output forms the new tokens and the earlier context forms the cached prefix.
Second, the length of tool call output is closely related to the tool call type.
We observe that different tool calls exhibit distinct length patterns (Figure~\ref{fig:tool-response-by-type}), providing a signal for the number of new tokens in the next turn.
For example, \texttt{rm} responses have a median length of only 21 tokens, compared with 2,149 tokens for \texttt{submit}, which submits all code modifications.
Because the tool call type is known upon request completion,
we use this signal to predict the loading bandwidth demand and guide KV cache placement before the next request arrives.

To predict a request's required loading bandwidth, \sys first uses a per-type histogram of historical tool-call outputs to predict the suffix-length distribution of the next turn.
Combined with a prefill computation-time model, this yields the distribution of the next turn's compute time and, under a predefined probability threshold $\rho$, the loading-time budget that avoids GPU stalls with high probability.
Finally, \sys models the KV loading time when a request's blocks are distributed across HBM, DRAM, and SSD, connecting the predicted loading-time budget to cross-tier block placement.

\parab{Problem input and output.}
The predictor maintains per-type suffix-length distributions $D$, a computation-time model $M_C$,and a multi-tier KV loading-time model $M_L$.
It is invoked when each request completes, taking the current context length $p$ ($N$ KV blocks) and the tool call type $\tau$ extracted from the generated tokens as inputs. It selects the corresponding suffix distribution and calculates the loading-time budget $C_\star$ (equivalently, the required effective loading bandwidth $B^\star$) for two-phase placement (Section~\ref{sec:blockwise-placement}).

\parab{Suffix length prediction.}
To predict the next turn's suffix length from historical observations of tool calls and tool responses, \sys first identifies the tool-call types from the model output.
For shell commands, it distinguishes operations such as \texttt{cat} and \texttt{pytest}, rather than treating all shell calls as one type.
Since only the total suffix length is observed, \sys treats each combination of tool-call types within a turn as a distinct type.

For each type $\tau$, \sys maintains a histogram of historical suffix lengths that groups lengths into buckets.
Let $s$ denote the next turn's suffix length and $\Delta$ the bucket width.
The histogram yields the suffix-length distribution $D=\{(s_i,w_i)\}$, where $s_i$ is the lower bound of the $i$-th bucket and $w_i=\Pr(s_i\le s<s_i+\Delta)$ is the fraction of historical suffixes in that bucket.
At prediction time, \sys uses the histogram matching the current turn's type $\tau$ if available. For an unseen multi-call type, it sums the output-length estimates for the individual calls. An individual call type without history falls back to the pooled histogram of all types. For compute-time prediction, we use the shortest suffix length in each bucket. This estimate is conservative for overlapping loading overhead because prefill computation time increases with suffix length.

\parab{Compute time prediction.}
Based on suffix length prediction, we further predict the computation time of the next-turn request.
As shown in Figure~\ref{fig:motivation-compute-vs-load}, for a fixed model and deployment configuration, the compute time of a prefill depends on both the prefix length $p$ and the suffix length $s$.
\sys estimates it with the computation model:
\begin{equation}
  M_{C}(p,s)=a\cdot p\cdot s+b\cdot s^2+c\cdot s+d.
  \label{eq:compute-time}
\end{equation}
Each term captures one source of prefill cost in modern LLMs.
In full attention, each suffix token computes attention scores over all $p+s$ tokens, yielding the $p\cdot s$ and $s^2$ terms.
In sparse attention and sliding-window attention, the attention has a cost proportional to \(s\) as each new token attends to a fixed number of selected tokens.
Projections and FFNs also incur a per-token cost proportional to $s$.
Finally, the constant $d$ captures fixed per-forward overheads such as kernel launches and potential linear-attention state updates.
With model-specific coefficients, this formulation covers dense, MoE, and various attention architectures.
\sys profiles prefill over a grid of prefix and suffix lengths offline and fits the coefficients.
Under the predicted suffix distribution $D$, the next turn's compute time is predicted as $M_{C}(p,s_i)$ with probability $w_i$.

\parab{Bandwidth demand determination.}
Under layerwise loading, a placement with loading time $M_{L}$ incurs negligible GPU stall if $M_{L}\le M_{C}(p,s)$.
Because $s$ is uncertain, the probability of full overlap is
\begin{equation}
  P_{\mathit{overlap}}(M_{L})
  = \sum_{i:\,M_{C}(p,s_i)\ge M_{L}} w_i.
  \label{eq:overlap-probability}
\end{equation}
With limited fast-tier capacity, requiring overlap for every possible suffix length is overly conservative.
Instead, \sys requires $P_{\mathit{overlap}}(M_{L})\ge\rho$, where $\rho$ is a configured probability threshold (e.g., $0.95$).
As $M_{C}(p,s)$ is non-decreasing in $s$, this condition holds if and only if $M_{L}\le M_{C}(p,s_\star)$, where $s_\star$ is the largest $s_i$ with $\Pr_{D}(s\ge s_i)\ge\rho$.
Thus, the loading-time budget under the overlap probability requirement is $C_\star=M_{C}(p,s_\star)$.
The corresponding bandwidth demand is $B^\star=\mathit{KVBytes}(N)/C_\star$.
A larger $\rho$ absorbs greater uncertainty in suffix prediction, yielding a tighter loading-time budget that retains more KV blocks in faster tiers.

\parab{KV loading time estimation.}
To evaluate whether a cross-tier KV placement satisfies the loading-time budget $C_\star$, \sys models the time to restore a request's $N$ prefix blocks distributed across storage tiers.
For a single storage tier $t$ with bandwidth $B_t$, time to load $n~(n>0)$  KV blocks is modeled as
\begin{equation}
  T_{t}(n)=\alpha_t+\frac{\mathit{KVBytes}(n)}{B_t},
  \label{eq:load-time}
\end{equation}
where $\mathit{KVBytes}(n)$ is the KV byte volume of $n$ blocks determined by the model architecture and block size, and $\alpha_t$ is the fixed per-load overhead (e.g., transfer setup and synchronization).
$B_t$ and $\alpha_t$ are profiled offline and continuously updated at runtime to account for potential bandwidth contention.
The linear scaling with $n$ matches the growth of load time with prefix length in Figure~\ref{fig:motivation-compute-vs-load}.

Now consider a general cross-tier placement layout $l=(h,d,x)$ with $h+d+x=N$, where $h$ blocks reside in HBM, $d$ blocks in DRAM, and $x$ blocks in SSD.
HBM-resident blocks require no transfer.
SSD-resident blocks are staged through DRAM before transferring to HBM, and SSD-to-DRAM reads are pipelined with DRAM-to-HBM transfers of DRAM-resident blocks.
Thus, all $d+x$ non-HBM blocks traverse the DRAM-to-HBM link while $x$ blocks traverse the SSD-to-DRAM link, giving the total KV loading time:
\begin{equation}
  M_{L}(h,d,x)=\max\bigl\{T_{\mathit{dram}}(d+x),\,T_{\mathit{ssd}}(x)\bigr\}.
  \label{eq:mixed-load-time}
\end{equation}
Any layout $l=(h,d,x)$ satisfying $M_{L}(h,d,x)\le C_\star$ meets the request's bandwidth demand with probability at least $\rho$.

\subsection{Two-Phase KV Cache Placement}
\label{sec:blockwise-placement}

Given the suffix-length distribution $D$, loading-time budget $C_\star$, computation and loading time models ($M_{C}$ and $M_{L}$) from Section~\ref{sec:safe-prediction}, \sys determines how to split each request's KV blocks across HBM, DRAM, and SSD.
For a request with $N$ prefix blocks, many cross-tier layouts $l=(h,d,x)$ can satisfy its loading bandwidth requirement ($M_{L}(h,d,x)\le C_\star$).
Moreover, the layouts of different requests' KV caches are tightly coupled under finite tier capacities.
Therefore, jointly searching for the globally optimal placement across all requests is intractable at runtime, especially without knowing future arrivals.

To handle this large placement search space efficiently, \sys adopts a lightweight \emph{two-phase heuristic} design.
First, \sys generates an initial layout for each completed request upon receiving its placement signal.
This layout meets the request's loading bandwidth requirement while consuming as little fast-tier capacity as possible.

Next, \sys performs stall-minimizing eviction whenever a new layout requires more space than a storage tier can provide.
It evaluates the impact of evicting each KV block to the next lower storage tier on the overall expected GPU stall, and selects the block with minimal impact to evict.
These two phases allow \sys to adaptively balance KV blocks across all storage tiers with negligible scheduling overhead.
We detail both phases below.

\parab{Phase 1: Lower-Tier-First Initial Placement.}
Upon receiving a placement signal for a completed request of $N$ prefix blocks, \sys seeks a cross-tier layout $l=(h,d,x)$ that satisfies the request's loading bandwidth requirement (i.e., $M_{L}(h,d,x)\le C_\star$).
This layout ensures full overlap with probability at least $\rho=0.95$, while following a lower-tier-first strategy:
because higher storage tiers are scarcer, \sys optimizes block occupancy top-down across the storage hierarchy.
It first minimizes the number of blocks in the highest tier, and then proceeds tier by tier downward to reduce each subsequent tier's occupancy as much as possible within the loading-time budget.
This greedy per-request choice reserves fast-tier capacity for bandwidth-demanding requests.

In our three-tier hierarchy of HBM, DRAM, and SSD, this top-down heuristic minimizes HBM blocks $h$ first and then minimizes DRAM blocks $d$ (equivalently maximizing SSD blocks $x$).
Crucially, under Equation~\eqref{eq:mixed-load-time}, minimizing $h$ and maximizing $x$ decouple cleanly without searching over all $O(N^2)$ layouts. The DRAM-to-HBM transfer time depends on the total number of non-HBM blocks, $m=d+x=N-h$. The minimum feasible $h$ is therefore the smallest value satisfying $T_{\mathit{dram}}(N-h)\le C_\star$. With $h$ fixed, moving blocks from DRAM to SSD leaves $m$ and the DRAM-to-HBM transfer time unchanged. We can thus maximize $x$ subject to $T_{\mathit{ssd}}(x)\le C_\star$, freeing DRAM capacity while keeping the total loading time within budget.

Algorithm~\ref{alg:blockwise-placement} implements this decoupled search in five steps using the suffix-length distribution $D=\{(s_i,w_i)\}$ and time models $M_{C}$ and $M_{L}$ from Section~\ref{sec:safe-prediction}:
\noindent\circN{1}~From $D$, select the largest suffix length $s_\star$ satisfying $\Pr_{D}(s\ge s_\star)\ge\rho$.
\noindent\circN{2}~Evaluate the loading-time budget $C_\star=M_{C}(p,s_\star)$.
\noindent\circN{3}~Find the smallest HBM block count $h\in\{0,\dots,N\}$ such that placing the remaining $N-h$ blocks in DRAM stays within the loading-time budget, i.e., $M_{L}(h,N-h,0)\le C_\star$; such an $h$ always exists because $M_{L}(N,0,0)=0$.
\noindent\circN{4}~With $h$ fixed, find the largest SSD block count $x\in\{0,\dots,m\}$ satisfying $M_{L}(h,m-x,x)\le C_\star$, leaving $d=m-x$ blocks in DRAM.
\noindent\circN{5}~Output the prefix-ordered layout $l=(h,d,x)$, placing the first $h$ blocks in HBM, the next $d$ blocks in DRAM, and the last $x$ blocks in SSD.
We place earlier prefix blocks in higher tiers to preserve contiguous prefix matching. Phase~2 maintains this ordering by evicting blocks from tail to head.

\begin{algorithm}[t]
  \caption{Initial placement generation}
  \label{alg:blockwise-placement}
  \small
  \algrenewcommand{\algorithmicrequire}{\textbf{Input:}}
  \algrenewcommand{\algorithmicensure}{\textbf{Output:}}
  \begin{algorithmic}[1]
    \Require Prefix length $p$ ($N$ blocks), suffix-length distribution $D$, loading model $M_{L}$, computation model $M_{C}$, probability threshold $\rho=0.95$
    \Ensure Initial layout $l=(h,d,x)$
    \Statex \hspace*{-\leftmargin}\textbf{procedure} \textsc{Place}($p,N,D,M_{L},M_{C},\rho$)
    \State $s_\star\gets\max\{s_i:\Pr_{D}(s\ge s_i)\ge\rho\}$
    \State $C_\star\gets M_{C}(p,s_\star)$ \Comment{Loading-time budget}
    \For{$h$ \textbf{in} $\operatorname{range}(0,N+1)$} \Comment{Minimize HBM blocks}
      \If{$M_{L}(h,N-h,0)\le C_\star$}
        \State \textbf{break}
      \EndIf
    \EndFor
    \State $m\gets N-h$
    \For{$x$ \textbf{in} $\operatorname{range}(m,-1,-1)$} \Comment{Maximize SSD blocks}
      \If{$M_{L}(h,m-x,x)\le C_\star$}
        \State \textbf{break}
      \EndIf
    \EndFor
    \State \Return $(h,m-x,x)$
  \end{algorithmic}
\end{algorithm}
\begin{algorithm}[t]
  \caption{Eviction penalty calculation}
  \label{alg:blockwise-penalty}
  \small
  \algrenewcommand{\algorithmicrequire}{\textbf{Input:}}
  \algrenewcommand{\algorithmicensure}{\textbf{Output:}}
  \begin{algorithmic}[1]
    \Require Prefix length $p$, suffix-length distribution $D$, current layout $l=(h,d,x)$, loading model $M_{L}$, computation model $M_{C}$
    \Ensure Penalties $\pi[1\ldots h+d]$ for HBM and DRAM blocks
    \Statex \hspace*{-\leftmargin}\textbf{procedure} \textsc{Penalties}($p,D,h,d,x,M_{L},M_{C}$)
    \Function{$E$}{$h',d',x'$} \Comment{Expected GPU stall}
      \State \Return $\sum_{(s_i,w_i)\in D} w_i\max\{M_{L}(h',d',x')-M_{C}(p,s_i),0\}$
    \EndFunction
    \State $(h',d',x')\gets(h,d,x)$
    \For{$b$ \textbf{in} $\operatorname{range}(h,0,-1)$} \Comment{HBM to DRAM}
      \State $\pi[b]\gets E(h'-1,d'+1,x')-E(h',d',x')$
      \State $(h',d')\gets(h'-1,d'+1)$
    \EndFor
    \State $(h',d',x')\gets(h,d,x)$
    \For{$b$ \textbf{in} $\operatorname{range}(h+d,h,-1)$} \Comment{DRAM to SSD}
      \State $\pi[b]\gets E(h',d'-1,x'+1)-E(h',d',x')$
      \State $(d',x')\gets(d'-1,x'+1)$
    \EndFor
    \State \Return $\pi$
  \end{algorithmic}
\end{algorithm}
 \parab{Phase 2: Stall-Minimizing Eviction.}
A new layout generated by Phase~1 can require more space than a storage tier currently has available.
When this occurs, \sys evicts KV blocks to the next lower storage tier to free space.
To minimize the impact on the overall expected GPU stall, \sys evaluates each block's eviction impact as a \emph{penalty}---the additional expected GPU stall caused by evicting that block to the next lower tier---and evicts the block with the minimal penalty first.
Candidates also include blocks awaiting placement in the target tier; if selected, these blocks are placed in the next lower tier.

For a request with prefix length $p$, layout $l=(h,d,x)$, and suffix-length distribution $D=\{(s_i,w_i)\}$, the expected GPU stall is
\begin{equation}
  E(h,d,x)=\sum_{(s_i,w_i)\in D} w_i\times\max\bigl\{
    M_{L}(h,d,x)-M_{C}(p,s_i),\,0\bigr\}.
  \label{eq:blockwise-expected-ttft}
\end{equation}
We define a block's eviction penalty $\pi$ as the marginal increase in $E$ caused by evicting it to the next lower tier.
Apparently, repeatedly evicting the candidate block with the smallest penalty can minimize the overall expected GPU stall added.

Within each tier, \sys evicts each request's blocks from tail to head to preserve contiguous prefix matching.
By the time a block becomes the candidate, all later blocks of the same request are already in lower tiers.
Thus, its penalty measures the exact marginal stall increase of evicting that block alone.
Algorithm~\ref{alg:blockwise-penalty} computes these penalties $\pi[1\ldots h+d]$ for all HBM and DRAM blocks along this tail-to-head eviction order.
\sys initializes a request's block penalties right after Phase~1 and updates only the affected request when eviction updates its layout, keeping scheduling overhead negligible.

To avoid indefinitely retaining KV that is unlikely to be reused, \sys also applies global LRU eviction across the hierarchy.
When overall storage utilization reaches 95\%, it uses blocks' last-access timestamps to remove the least recently used 10\% of blocks, regardless of penalty.
In this way, bandwidth demand determines where to store KV, while overall reuse probability determines whether to retain it.

\subsection{Fully-Pipelined KV Loading}
\label{sec:pipeline}
\begin{figure}[t]
  \centering
  \includegraphics[width=\columnwidth]{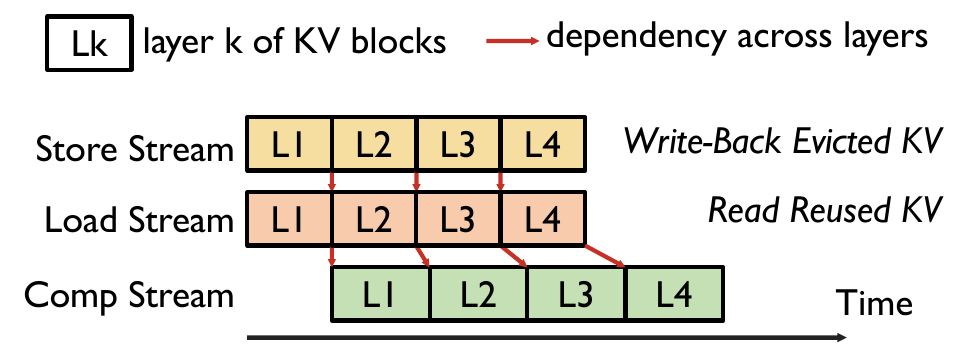}
  \caption{Unblocking pipeline for cached-prefix restoration. The store stream writes back evicted KV, the load stream restores reused KV, and the computation stream consumes it.}
  \label{fig:unblocking-pipeline}
\end{figure}
Existing hierarchical KV caching systems widely adopt inclusive, write-through placement that replicates upper-tier KV blocks into lower tiers~\cite{vllm-repo,sglang-repo,lmcache,mooncake}.
Inclusive placement avoids eviction delays when HBM fills up.
The evicted HBM blocks can simply be discarded because lower-tier copies already exist.
However, these replicas occupy lower-tier capacity that could otherwise serve other requests.
To make the capacity available to more requests, \sys chooses exclusive storage without persistent replicas.

To remove the overhead of block eviction in exclusive storage, \sys introduces \emph{fully-pipelined KV loading}, which overlaps KV eviction, KV loading, and prefill computation together across both newly computed and cached tokens.
Specifically, an arriving request with a cached prefix needs to allocate HBM slots for two types of tokens: uncached \emph{suffix} tokens whose KV is newly computed during prefill, and cached \emph{prefix} tokens loaded from lower tiers.
\sys decouples suffix and prefix slot allocation to overlap eviction, loading, and computation with minimal extra HBM space:

\parab{Chunk-prefill reservation for newly computed tokens.}
Modern LLM serving systems use chunked prefill to guarantee TTFT, reduce peak GPU memory usage, and enable data-parallel attention balancing~\cite{trtllm-chunked-prefill,sarathi-serve,deepinfer-deployment-qa}.
With chunked prefill, each forward pass processes at most one chunk of new tokens (e.g., 8192), requiring at most one chunk's worth of free HBM KV slots.
\sys therefore reserves only one prefill chunk of free HBM space to avoid allocation waiting for new tokens.
At both request scheduling and placement-signal arrival, whenever free HBM space falls below this threshold, \sys asynchronously evicts the lowest-penalty HBM blocks (selected via Phase~2 in Section~\ref{sec:blockwise-placement}) to DRAM to replenish the reserve.

\parab{Layerwise store--load--compute pipelining for cached prefix tokens.}
When free HBM slots are insufficient to restore an incoming request's cached prefix, \sys selects the lowest-penalty victim blocks and reuses their slots layer by layer, rather than waiting for evictions.
Figure~\ref{fig:unblocking-pipeline} shows how \sys overlaps KV write-back, KV loading, and prefill computation across three CUDA streams.

Before the forward pass, \sys assigns each prefix block to either a free HBM slot or a slot occupied by a selected victim block.
For each layer, the store stream writes the victim blocks' KV back to preallocated DRAM space.
In parallel, the load stream transfers the incoming KV into a reusable GPU staging buffer.
The load stream waits for that layer's write-back to complete before scattering the new KV into the same slots.
Once scatter completes, it signals the compute stream to execute the layer.
Per-layer CUDA events enforce these dependencies, allowing computation on one layer to overlap with write-back and loading for subsequent layers.

Cached prefix blocks reuse the evicted blocks' HBM slots, while newly computed suffix blocks use the chunk-sized reserve.
Beyond the small reusable staging buffer, \sys therefore reserves only one prefill chunk of free KV slots, enabling overlapped execution with minimal extra HBM space.

\section{Implementation}
\label{sec:implementation}

\parab{System integration.}
We implement \sys with approximately 3,200 lines of Python and 2,800 lines of C++/CUDA on top of vLLM 0.23.0~\cite{vllm}, LMCache 0.4.6~\cite{lmcache}, and Mooncake 0.3.10.post2~\cite{mooncake}, with Dynamo 1.3.1~\cite{dynamo} coordinating the prefill and decode workers. We extend vLLM's scheduler and block manager to track placement decisions and block ownership. LMCache integrates KV-cache lookup, layerwise offloading and restoration with vLLM, using Mooncake Store as the DRAM and SSD storage backend.

\parab{Priority queue.}
\sys replaces vLLM's recency-ordered free-block queue with a C++ indexed min-heap to support dynamic block priorities for evictions. \sys supports batched queue operations to reduce per-block Python calls.

\parab{Storage access optimizations.}
We register Mooncake's DRAM segments with \texttt{cudaHostRegister}~\cite{cuda-runtime-memory}, enabling direct transfers to and from GPU staging buffers without an intermediate CPU copy. For local SSD hits, a C++ loader reads KV data directly from local files into pinned host buffers for later transfer to the GPU, bypassing the storage-service RPC and extra transfer between host buffers.

\parab{Hybrid-model support.}
For hybrid models, \sys keeps the recurrent states of linear-attention layers in HBM for prefix reuse. KV blocks from full- and sparse-attention layers are placed across HBM, DRAM, and SSD according to our placement policy. For sparse-attention layers, the KV loading-time estimates also cover indexer-key transfers. \sys offloads and restores each KV block together with its indexer keys.

\section{Evaluation}
\label{sec:evaluation}

\subsection{Experimental Setup}
\label{sec:eval-setup}
\parab{Testbed.}
All experiments are conducted on a single GPU server equipped with 8 NVIDIA H20 (96~GB) GPUs interconnected via NVLink and connected to the host via 64GB/s PCIe Gen5.
The server has two 96-core AMD EPYC 9K84 CPUs, 1.2~TiB of host memory, and two 6.4~TB NVMe SSDs with 13GB/s bandwidth.

\begin{table}[t]
  \centering
  \caption{Length statistics of workloads (in tokens).}
  \label{tab:workload-lengths}
  \setlength{\tabcolsep}{4pt}
  \begin{tabular*}{\columnwidth}{@{\extracolsep{\fill}}lrrrr@{}}
    \toprule
    Workload & prefix P50 & prefix P90 & suffix P50 & suffix P90 \\
    \midrule
    SWE & 9.0K & 38.5K & 611 & 2.8K \\
    TraceLab & 34.5K & 57.5K & 608 & 5.1K \\
    \bottomrule
  \end{tabular*}
  \vspace{-1em}
\end{table}
\begin{figure*}[t]
  \centering
  \includegraphics[width=\textwidth]{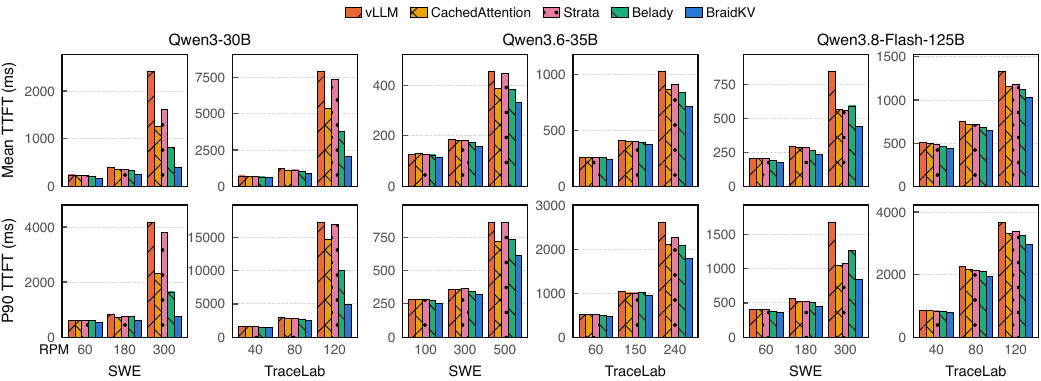}
  \caption{Mean TTFT (top) and P90 TTFT (bottom) of \sys and baselines.}
  \label{fig:eval-ttft-vs-rpm}
\end{figure*}
\parab{Models.}
We evaluate three mixture-of-experts (MoE) models with different sizes and attentions:
\begin{itemize}[leftmargin=*]
  \item \textbf{Qwen3-30B.} Qwen3-30B-A3B~\cite{qwen3-30b-instruct-2507} uses full attention with grouped-query attention (GQA).
  \item \textbf{Qwen3.6-35B.} Qwen3.6-35B-A3B~\cite{qwen36-35b-fp8} combines full attention and Gated DeltaNet linear attention in a 1:3 ratio.
  \item \textbf{Qwen3.8-Flash-125B.} Qwen3.8-Flash-Next~\cite{qwen38-flash-next-fp8} combines indexer-based sparse attention and Gated DeltaNet linear attention in a 1:3 ratio.
\end{itemize}
We adopt a prefill--decode disaggregated deployment and use TP2/EP2 for Qwen3-30B and Qwen3.6-35B, and TP4/EP4 for Qwen3.8-Flash-125B. All models are deployed with 1P1D and the chunked prefill size is 8192 tokens.

\parab{Workloads.}
We use two coding-agent datasets with tool call information: (1) SWE~\cite{swe-smith,swe-smith-trajectories}, based on SWE-smith trajectories generated by SWE-agent with Claude 3.7 Sonnet on software engineering tasks, and (2) TraceLab~\cite{tracelab}, based on traces of developers' daily use of Claude Code and Codex.
Table~\ref{tab:workload-lengths} summarizes the prefix and suffix length distributions of the evaluation workloads.
We generate arrival times for each request using a Poisson process at the configured request rate (requests per minute, RPM), and preserve the request order within each session.
Under each scenario, we select appropriate RPM settings so that the lowest RPM incurs negligible queuing, while the highest represents heavy load.

\parab{Baselines.}
We compare \sys with the following baselines:
\begin{itemize}[leftmargin=*]
  \item \textbf{vLLM.} vLLM integrated with Mooncake uses LRU to manage KV cache across multiple tiers. It retains recently accessed KV blocks in higher tiers and evicts the least recently used blocks when space is needed. This mechanism is widely used in LLM serving frameworks~\cite{vllm-repo,sglang-repo,tensorRT}.
  \item \textbf{Belady.} This oracle policy evicts KV blocks whose next accesses are farthest in the future, retaining blocks that will be reused sooner~\cite{belady1966}. It serves as an upper bound for any reuse-based KV eviction policies.
  \item \textbf{CachedAttention (CA).} It extends LRU by protecting KV needed by queued requests from eviction and prefetching it from SSD to DRAM~\cite{cachedattention}.
  \item \textbf{Strata.} It reschedules requests to form batches that balance computation and I/O, while also enabling SSD-to-DRAM prefetching~\cite{strata}.
\end{itemize}
The storage access optimizations described in Section~\ref{sec:implementation} are also applied to all baselines.

\subsection{End-to-End Performance}
\label{sec:eval-e2e}

We first evaluate the performance of \sys and baselines under end-to-end experiments.

\parab{TTFT across request rates.}
Figure~\ref{fig:eval-ttft-vs-rpm} shows the TTFT of all systems under various models, datasets, and request rates.
\sys achieves the lowest mean and P90 TTFT across all evaluated settings.
Specifically, \sys reduces mean-TTFT by $1.1$--$5.9\times$, $1.1$--$2.0\times$, $1.1$--$3.1\times$, and $1.1$--$3.9\times$ over vLLM, Belady, CA, and Strata, respectively, and lowers P90-TTFT by $1.1$-$5.5\times$ across these baselines.

The improvement over vLLM and Belady shows the benefits of bandwidth-demand-aware KV placement, rather than retaining KV based only on reuse distance.
CachedAttention and Strata use KV prefetching or request rescheduling to overlap loading with computation, but achieve narrow performance gains as their benefits depend on the length and composition of the waiting queue. A short queue offers few opportunities to prefetch KV or select balanced batches. Even with long queuing, the efficiency of them is also limited by the distribution of requests: if most queued requests have short computation times and long loading times, it is hard to prefetch in time or form a valid batch.
\sys instead matches each request's KV loading time to computation at the placement time.

The improvements of \sys are larger on Qwen3-30B because its full-attention architecture requires loading more cached KV during prefill, causing more severe GPU stalls under the baselines. In contrast, Qwen3.6 and Qwen3.8 use linear attention in most layers, reducing both KV loading and attention's share of prefill time. These models offer less room for KV placement optimization, but \sys still exploits the remaining space to reduce TTFT.

\begin{figure}[t]
  \centering
  \begin{minipage}[t]{0.49\columnwidth}
    \centering
    \includegraphics[width=\linewidth]{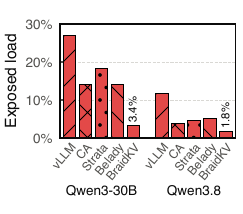}
    \captionsetup{justification=raggedright}
    \caption{Average exposed load ratio during prefill.}
    \label{fig:eval-load-vs-compute}
  \end{minipage}%
  \hfill
  \begin{minipage}[t]{0.49\columnwidth}
    \centering
    \includegraphics[width=\linewidth]{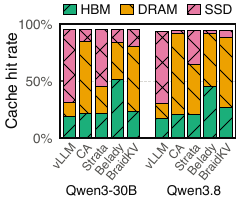}
    \captionsetup{justification=raggedright}
    \caption{Token hit across storage tiers.}
    \label{fig:eval-cache-hit}
  \end{minipage}
  \vspace{-1em}
\end{figure}

\parab{Exposed load time.}
To understand the source of \sys's TTFT improvements,
Figure~\ref{fig:eval-load-vs-compute} reports the fraction of prefill time spent waiting for KV loading on SWE trace at RPM 300. On Qwen3-30B, this fraction is 26.9\% under vLLM and 14.1--18.3\% under CA, Strata, and Belady. \sys reduces it to 3.4\%. On Qwen3.8, \sys reduces this fraction to 1.8\%.
In absolute terms, \sys reduces the mean GPU stall time per request by 55.3\%--90.7\% across all baselines.
The results show that by placing KV according to each request's loading bandwidth demand, \sys hides more loading behind computation and reduces GPU stalls.
The remaining exposed load time arises from swap-in setup and pipeline startup costs, such as enqueuing batched DMA copies and scatter kernels to load stream and waiting for the first layer's KV to be loaded.

\parab{Cache hits across tiers.}
Figure~\ref{fig:eval-cache-hit} further shows the fraction of prompt tokens served from each tier in the experiment with SWE dataset at RPM 300. On Qwen3-30B, LRU serves 63.5\% of prompt tokens from SSD. With high session concurrency, requests from different sessions interleave, making the aggregate KV working set exceed HBM and DRAM capacity. Under this access pattern, LRU repeatedly evicts KV just before reuse, resulting in poor hit rates of higher tiers. In contrast, Belady's oracle eviction policy maximizes higher tier hits with highest HBM hit ratio (51.4\%), and highest HBM+DRAM hit (84.2\%).
However, higher fast-tier hit rates do not necessarily translate into GPU stall reduction, as shown in Figures~\ref{fig:eval-load-vs-compute}.
This supports \sys's insight that maximizing hit ratio in fast tiers cannot ensure low loading overhead, as it may leave bandwidth-demanding requests' KV in slower tiers, which introduces significant I/O stalls.

\subsection{Ablation Study}
\label{sec:eval-ablation}
We evaluate the contributions of three components of \sys: request-specific suffix prediction, unblocking pipeline, and slow-tier-first placement on SWE across all three models and three RPMs. We enable one component at a time:
\begin{itemize}[leftmargin=*]
  \item \textbf{Origin.} Use the trace's mean next-turn suffix length, higher-tier-first placement, and blocking write-back, with neither reservation nor pipelined swap-in/out. The higher-tier-first policy prioritizes the highest tier to meet loading bandwidth demand. When that tier is full, it falls back to lower tiers without evicting existing KV.
  \item \textbf{+ Prediction.} Replace the fixed suffix with a predicted suffix to determine the loading-time budget (Section~\ref{sec:safe-prediction}).
  \item \textbf{+ Unblocking Pipeline.} Enable reservation and pipelined swap-in/out introduced in Section~\ref{sec:pipeline}.
  \item \textbf{+ LowerTierFirst.} Replace higher-tier-first policy with slow-tier-first placement, equipped with stall-minimizing evictions (Section~\ref{sec:blockwise-placement}). This is the full \sys.
\end{itemize}

\begin{figure}[t]
  \centering
  \includegraphics[width=\columnwidth]{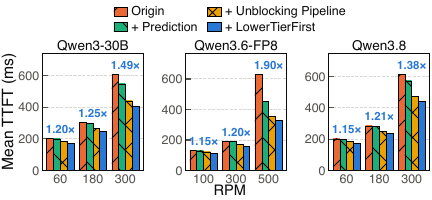}
  \caption{Ablation study of \sys. Blue annotations show \sys improvements compared to Origin.}
  \label{fig:eval-ablation}
\end{figure}

As shown in Figure~\ref{fig:eval-ablation}, suffix prediction reduces mean TTFT by 1.1--27.8\%. In the Origin configuration, when the actual suffix is shorter than the mean, the target load time exceeds the actual computation time, causing GPU stalls. \sys instead estimates bandwidth demand from a P95 suffix-length lower bound for each request type. This maximizes the chance of overlap while avoiding the overprovisioning caused by using a global minimum. Adding the unblocking pipeline removes write-back waits and further reduces mean TTFT by 5.6--22.1\%. LowerTierFirst reduces mean TTFT by another 5.9--7.6\% by leaving fast-tier space for KV with higher penalties. Higher-tier-first also considers bandwidth demand, but assigns space on a first-come, first-served basis rather than by penalty. Earlier HBM-needed KV can therefore fill HBM regardless of the penalties associated with later KV.

\vspace{-1em}
\subsection{Effectiveness of Demand Prediction}
\label{sec:eval-prediction}

We evaluate the accuracy of \sys's bandwidth demand prediction (Section~\ref{sec:safe-prediction}), which consists of estimating computation and loading times, and using the suffix-length distribution to select a loading-time budget for the next turn.

\begin{figure}[t]
  \centering
  \includegraphics[width=\columnwidth]{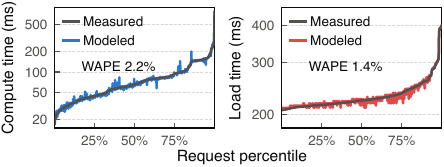}
  \caption{Modeled and measured compute/load times on SWE with Qwen3-30B. The right panel excludes requests with zero KV loading time.}
  \label{fig:eval-time-model-accuracy}
\end{figure}

\parab{Time-model accuracy.}
As introduced in Section~\ref{sec:safe-prediction}, we fit the computation and loading models through a grid of prefix, suffix length, and various cross-layer KV hits. Figure~\ref{fig:eval-time-model-accuracy} demonstrates the accuracy of models, where we compare the modeled times with measured times for experiment requests in Section~\ref{sec:eval-e2e}. To isolate time-model error from suffix-prediction error, we use each request's actual suffix length as an oracle input.
The modeled curves closely follow the measurements: The weighted absolute percentage error (WAPE), defined as $\sum_i |\widehat{T}_i-T_i|/\sum_i T_i$, is 2.2\% for computation and 1.4\% for loading. The P90 per-request absolute percentage errors are 5.3\% and 2.8\%. These results show that the fitted models accurately capture the actual computation and loading costs, supporting their use in guiding KV placement.

\parab{Predicted loading-time budget.}
We next replace the oracle suffix with the tool-conditioned suffix distribution, constructed from remaining sessions in whole dataset disjoint from the evaluation workload. For a probability threshold $\rho$, the predictor selects the largest suffix length $s_\star$ satisfying $\Pr(s\ge s_\star)\ge\rho$ and converts it into a target load time, $C_\star=M_{C}(p,s_\star)$. This target is the loading-time budget supplied to placement.

\begin{figure}[t]
  \centering
  \includegraphics[width=\columnwidth]{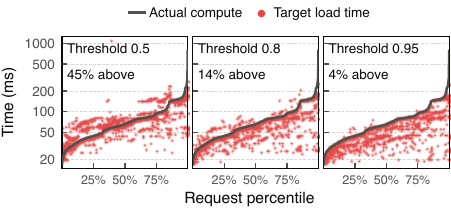}
  \caption{Target load time under different threshold $\rho$, and actual next-turn computation time on SWE with Qwen3-30B.}
  \label{fig:eval-target-vs-actual-compute}
\end{figure}

Figure~\ref{fig:eval-target-vs-actual-compute} compares this budget with the next turn's measured computation time for requests. Increasing $\rho$ from 0.5 to 0.8 and 0.95 reduces the fraction of targets exceeding measured computation time from 45\% to 14\% and 4\%, respectively. At our chosen threshold of 0.95, the median target is 85\% of the measured computation time. Thus, the predictor usually selects a loading budget that fits within the next turn's computation.

 \vspace{-1em}
\subsection{Benefits of Exclusive Storage with Fully-Pipelined KV loading}
\label{sec:eval-exclusive}

\sys employs exclusive storage with fully-pipelined KV loading to enlarge KV cache space in low storage tiers (Section~\ref{sec:pipeline}).
We evaluate how this optimization increases effective cache capacity and how fully pipelined KV loading removes allocation blocking. The experiments are conducted using Qwen3-30B.
\begin{figure}[t]
  \centering
  \includegraphics[width=\columnwidth]{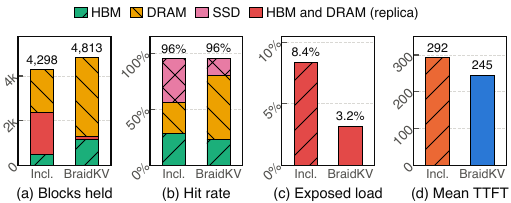}
  \caption{Inclusive \sys versus exclusive \sys on SWE with Qwen3-30B at 180~RPM.}
  \label{fig:eval-exclusive-capacity}
\end{figure}

\parab{Effective cache capacity.}
We replay SWE at 180~RPM and compare inclusive \sys with exclusive \sys, both armed with unblocking pipeline. Figure~\ref{fig:eval-exclusive-capacity} shows distinct cached blocks at a steady-state snapshot, token hit fractions, exposed load ratio, and mean TTFT: (a) \sys stores 12.0\% more distinct KV blocks across HBM and DRAM than inclusive caching by reducing cross-tier replication. The remaining replicas in \sys are temporary: \sys retains lower-tier copies during KV reuse until the next placement decision of the blocks arrives. If placement is unchanged, \sys simply discards the HBM copies, avoiding unnecessary data movement.
(b) Avoiding persistent replicas allows DRAM to retain more DRAM-needed KV, reducing harmful evictions caused by capacity pressure (Section~\ref{sec:blockwise-placement}). As a result, the DRAM hit fraction increases from 27\% to 57\%, while the SSD fraction decreases from 40\% to 15\%. (c) The exposed load ratio, measured as total exposed loading time divided by total prefill time, falls from 8.4\% to 3.2\%. (d) Mean TTFT decreases by 16.0\%.

Note that inclusive \sys already outperforms all baselines in Figure~\ref{fig:eval-ttft-vs-rpm} under the same setting, i.e., the key placement design is sufficient to obtain improvements, and the exclusive design further increases \sys's benefits.

\parab{Pipelined KV swapping.}
We evaluate whether pipelined KV swap-in/out avoids allocation blocking under different prefix-to-suffix ratios. We issue requests one at a time, restoring their cached prefixes from DRAM. We reserve HBM space equal to one prefill chunk for suffix tokens and fill the remaining space with cached KV, forcing larger prefixes to evict existing blocks. We compare \sys with \texttt{Ideal}, which has sufficient free HBM and requires no write-back, and \texttt{Wait}, which waits for write-back whenever additional space is needed. \sys instead pipelines KV swap-in/out with computation.
\begin{figure}[t]
  \centering
  \includegraphics[width=\columnwidth]{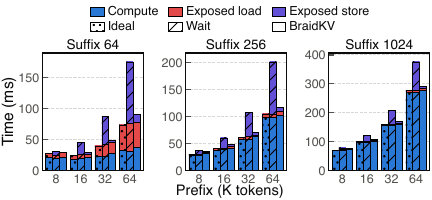}
  \caption{TTFT breakdown across prefix and suffix lengths.}
  \label{fig:eval-unblocking-breakdown}
\end{figure}

Figure~\ref{fig:eval-unblocking-breakdown} shows that \sys reduces TTFT by 2--48\% compared with \texttt{Wait} and its latency is only $1.05$--$1.25\times$ of \texttt{Ideal}, showing that the pipeline avoids KV allocation blocking efficiently. Longer suffixes increase computation time, providing more opportunity to overlap KV write-back, so the relative gap between \sys and \texttt{Ideal} generally narrows.
\vspace{-1em}
\section{Related Work}
\label{sec:related_work}

\parab{KV cache management.}
LLM serving systems store currently unused KV cache for future reuse.
Existing works move inactive KV cache to CPU memory or SSDs to expand storage capacity~\cite{cachedattention,pensieve,flashgen,mooncake}.
To determine KV placement across storage tiers, existing methods broadly adopt reuse-based policies, which evict less frequently used blocks to lower storage tiers~\cite{vllm,sglang,kv-cache-in-the-wild,bidaw}.
Moreover, they reduce KV loading cost by compressing KV tensors~\cite{cachegen,kvcodec}, loading KV only for tokens selected for attention~\cite{infinigen,hisparse,echo}, adjusting KV block layout to accelerate I/O~\cite{strata}, and dynamically batching requests to overlap loading with computation~\cite{strata,moe-lightning}.
However, these works only optimize KV restoration at load time rather than considering loading efficiency during KV placement.
\sys considers the overlap between loading and computation when deciding KV placement, minimizing overall exposed loading overhead.
\sys can further benefit from these loading optimizations, such as layout optimization and dynamic batching.

\parab{KV transfer optimization.}
Another line of work accelerates KV cache transfers by harvesting underutilized network and interconnect bandwidth.
DualPath~\cite{dualpath} leverages idle decode-side NICs to fetch KV from remote storage. FuseLink and TurboBus~\cite{fuselink,turbobus} pool NVLink and PCIe across GPUs for faster data transfer. Aqua and MemServe~\cite{aqua,memserve} support accessing KV of peer GPUs over NVLink, which helps extend \sys's exclusive storage across prefill instances through direct KV transfers, without a shared write-through tier.
Overall, these optimizations are orthogonal to \sys and can be combined with \sys to further eliminate I/O waiting or adapt to large-scale systems. %
\vspace{-0.5em}
\section{Conclusion}
\label{sec:conclusion}

This paper introduces \sys, a KV cache management system that reduces GPU stalls in agentic serving by matching KV placement to each request's loading bandwidth demand.
\sys achieves this through tool-aware demand prediction, cross-tier KV splitting, and fully pipelined KV loading that overlaps write-back with loading and computation.

 \label{counter:body-stop}

\clearpage
\label{counter:ref-start}

\label{counter:ref-stop}
\clearpage
\clearpage


\begin{thebibliography}{10}

\bibitem{react}
Shunyu Yao, Jeffrey Zhao, Dian Yu  et~al.
\newblock ``{ReAct}: Synergizing reasoning and acting in language models''.
\newblock In {\em Proceedings of the International Conference on Learning
  Representations (ICLR)}, 2023.

\bibitem{toolformer}
Timo Schick, Jane Dwivedi-Yu, Roberto Dess{\`\i}  et~al.
\newblock ``{Toolformer}: Language models can teach themselves to use tools''.
\newblock In {\em Advances in Neural Information Processing Systems (NeurIPS)},
  volume~36, 2023.

\bibitem{swe-agent}
John Yang, Carlos~E. Jimenez, Alexander Wettig  et~al.
\newblock ``{SWE-agent}: Agent-computer interfaces enable automated software
  engineering''.
\newblock In {\em Advances in Neural Information Processing Systems (NeurIPS)},
  volume~37, pages 50528--50652, 2024.

\bibitem{openhands}
Xingyao Wang, Boxuan Li, Yufan Song  et~al.
\newblock ``{OpenHands}: An open platform for {AI} software developers as
  generalist agents''.
\newblock In {\em Proceedings of the International Conference on Learning
  Representations (ICLR)}, 2025.

\bibitem{claude-code}
{Anthropic}.
\newblock ``{Claude Code}''.
\newblock \url{https://github.com/anthropics/claude-code}, 2025.

\bibitem{codex}
{OpenAI}.
\newblock ``{Codex}''.
\newblock \url{https://github.com/openai/codex}, 2025.

\bibitem{agentic-workload-characteristics}
Yichao Yuan, Ankita Nayak, Souvik Kundu  and Nishil Talati.
\newblock ``Agentic {AI} workload characteristics''.
\newblock arXiv preprint arXiv:2605.26297, 2026.
\newblock [Online]. Available: \url{https://arxiv.org/abs/2605.26297}.

\bibitem{tracelab}
Kan Zhu, Mathew Jacob, Chenxi Ma  et~al.
\newblock ``{TraceLab}: Characterizing coding agent workloads for {LLM}
  serving''.
\newblock arXiv preprint arXiv:2606.30560, 2026.
\newblock Trace release v0.0.2:
  \url{https://github.com/uw-syfi/TraceLab/releases/tag/v0.0.2}.

\bibitem{dualpath}
Yongtong Wu, Shaoyuan Chen, Rilin Huang  et~al.
\newblock ``{DualPath}: Accelerating agentic {LLM} inference by harvesting
  disaggregated {KV-Cache} storage {I/O}''.
\newblock In {\em Proceedings of the ACM SIGCOMM 2026 Conference}, pages
  16--29. 2026.

\bibitem{strata}
Zhiqiang Xie, Ziyi Xu, Mark Zhao  et~al.
\newblock ``{Strata}: Hierarchical context caching for long context language
  model serving''.
\newblock In {\em 20th USENIX Symposium on Operating Systems Design and
  Implementation (OSDI 26)}, pages 1--16. 2026.

\bibitem{sglang}
Lianmin Zheng, Liangsheng Yin, Zhiqiang Xie  et~al.
\newblock ``{SGLang}: Efficient execution of structured language model
  programs''.
\newblock In {\em Advances in Neural Information Processing Systems (NeurIPS)},
  volume~37, pages 62557--62583, 2024.

\bibitem{mooncake}
Ruoyu Qin, Zheming Li, Weiran He  et~al.
\newblock ``{Mooncake}: Trading more storage for less computation---a
  {KVCache-centric} architecture for serving {LLM} chatbot''.
\newblock In {\em 23rd USENIX Conference on File and Storage Technologies (FAST
  25)}, pages 155--170. 2025.

\bibitem{lmcache}
Yuhan Liu, Jiayi Yao, Yihua Cheng  et~al.
\newblock ``{LMCache}: An efficient {KV} cache layer for enterprise-scale {LLM}
  inference''.
\newblock arXiv preprint arXiv:2510.09665, 2025.

\bibitem{cachedattention}
Bin Gao, Zhuomin He, Puru Sharma  et~al.
\newblock ``Cost-efficient large language model serving for multi-turn
  conversations with {CachedAttention}''.
\newblock In {\em 2024 USENIX Annual Technical Conference (USENIX ATC 24)},
  pages 111--126. 2024.

\bibitem{vllm-repo}
{vLLM Team}.
\newblock ``{vLLM}''.
\newblock GitHub repository, \url{https://github.com/vllm-project/vllm}, 2026.
\newblock Accessed: 2026-11-27.

\bibitem{sglang-repo}
{SGLang Team}.
\newblock ``{SGLang}''.
\newblock GitHub repository, \url{https://github.com/sgl-project/sglang}, 2026.
\newblock Accessed: 2026-11-27.

\bibitem{kv-cache-in-the-wild}
Jiahao Wang, Jinbo Han, Xingda Wei  et~al.
\newblock ``{KVCache} cache in the wild: Characterizing and optimizing
  {KVCache} cache at a large cloud provider''.
\newblock In {\em 2025 USENIX Annual Technical Conference (USENIX ATC 25)},
  pages 465--482. 2025.

\bibitem{bidaw}
Shipeng Hu, Guangyan Zhang, Yuqi Zhou  et~al.
\newblock ``{Bidaw}: Enhancing key-value caching for interactive {LLM} serving
  via bidirectional computation--storage awareness''.
\newblock In {\em 24th USENIX Conference on File and Storage Technologies (FAST
  26)}, pages 101--116. 2026.

\bibitem{tip}
R.~Hugo Patterson, Garth~A. Gibson, Eka Ginting, Daniel Stodolsky  and Jim
  Zelenka.
\newblock ``Informed prefetching and caching''.
\newblock In {\em Proceedings of the 15th ACM Symposium on Operating Systems
  Principles (SOSP)}, 1995.

\bibitem{attention-is-all-you-need}
Ashish Vaswani, Noam Shazeer, Niki Parmar  et~al.
\newblock ``Attention is all you need''.
\newblock In {\em Advances in Neural Information Processing Systems},
  volume~30, pages 5998--6008, 2017.

\bibitem{gpt3}
Tom~B. Brown, Benjamin Mann, Nick Ryder  et~al.
\newblock ``Language models are few-shot learners''.
\newblock In {\em Advances in Neural Information Processing Systems (NeurIPS)},
  volume~33, pages 1877--1901, 2020.

\bibitem{llama}
Hugo Touvron, Thibaut Lavril, Gautier Izacard  et~al.
\newblock ``{LLaMA}: Open and efficient foundation language models''.
\newblock arXiv preprint arXiv:2302.13971, 2023.

\bibitem{deepseek-v32}
{DeepSeek-AI}.
\newblock ``{DeepSeek-V3.2}: Pushing the frontier of open large language
  models''.
\newblock arXiv preprint arXiv:2512.02556, 2025.

\bibitem{nsa}
Jingyang Yuan, Huazuo Gao, Damai Dai  et~al.
\newblock ``Native sparse attention: Hardware-aligned and natively trainable
  sparse attention''.
\newblock In {\em Proceedings of the 63rd Annual Meeting of the Association for
  Computational Linguistics (Volume 1: Long Papers)}, pages 23078--23097. 2025.

\bibitem{quest}
Jiaming Tang, Yilong Zhao, Kan Zhu  et~al.
\newblock ``{QUEST}: Query-aware sparsity for efficient long-context {LLM}
  inference''.
\newblock In {\em Proceedings of the 41st International Conference on Machine
  Learning (ICML)}, volume 235 of {\em Proceedings of Machine Learning
  Research}, pages 47901--47911. 2024.

\bibitem{qwen38-next}
{Qwen Team}.
\newblock ``On the design of {Qwen3.8-Next} architecture: Evaluation,
  efficiency, and training stability''.
\newblock arXiv preprint arXiv:2608.30320, 2026.
\newblock [Online]. Available: \url{https://arxiv.org/abs/2608.30320}.

\bibitem{longformer}
Iz~Beltagy, Matthew~E. Peters  and Arman Cohan.
\newblock ``{Longformer}: The long-document transformer''.
\newblock arXiv preprint arXiv:2004.05150, 2020.

\bibitem{mistral-7b}
Albert~Q. Jiang, Alexandre Sablayrolles, Arthur Mensch  et~al.
\newblock ``{Mistral 7B}''.
\newblock arXiv preprint arXiv:2310.06825, 2023.

\bibitem{linear-transformer}
Angelos Katharopoulos, Apoorv Vyas, Nikolaos Pappas  and Fran{\c{c}}ois
  Fleuret.
\newblock ``Transformers are {RNNs}: Fast autoregressive transformers with
  linear attention''.
\newblock In {\em Proceedings of the 37th International Conference on Machine
  Learning (ICML)}, volume 119 of {\em Proceedings of Machine Learning
  Research}, pages 5156--5165. 2020.

\bibitem{gla}
Songlin Yang, Bailin Wang, Yikang Shen, Rameswar Panda  and Yoon Kim.
\newblock ``Gated linear attention transformers with hardware-efficient
  training''.
\newblock In {\em Proceedings of the 41st International Conference on Machine
  Learning (ICML)}, volume 235 of {\em Proceedings of Machine Learning
  Research}, pages 56501--56523. 2024.

\bibitem{gated-deltanet}
Songlin Yang, Jan Kautz  and Ali Hatamizadeh.
\newblock ``Gated delta networks: Improving {Mamba2} with delta rule''.
\newblock In {\em Proceedings of the International Conference on Learning
  Representations (ICLR)}, 2025.

\bibitem{gpt-oss}
{OpenAI}.
\newblock ``{gpt-oss-120b} \& {gpt-oss-20b} model card''.
\newblock arXiv preprint arXiv:2508.10925, 2025.

\bibitem{gemma3}
{Gemma Team}.
\newblock ``{Gemma 3} technical report''.
\newblock arXiv preprint arXiv:2503.19786, 2025.

\bibitem{qwen3-next}
{Qwen Team}.
\newblock ``{Qwen3-Next}: Towards ultimate training \& inference efficiency''.
\newblock Qwen Blog,
  \url{https://qwen.ai/blog?id=4074cca80393150c248e508aa62983f9cb7d27cd},
  September 2025.
\newblock Accessed: 2026-11-26.

\bibitem{kimi-linear}
{Kimi Team}.
\newblock ``{Kimi Linear}: An expressive, efficient attention architecture''.
\newblock arXiv preprint arXiv:2510.26692, 2025.

\bibitem{minimax-m1}
{MiniMax}.
\newblock ``{MiniMax-M1}: Scaling test-time compute efficiently with lightning
  attention''.
\newblock arXiv preprint arXiv:2506.13585, 2025.

\bibitem{swe-smith}
John Yang, Kilian Lieret, Carlos~E. Jimenez  et~al.
\newblock ``{SWE-smith}: Scaling data for software engineering agents''.
\newblock arXiv preprint arXiv:2504.21798, 2025.

\bibitem{swe-smith-trajectories}
{SWE-bench}.
\newblock ``{SWE-smith Trajectories}''.
\newblock
  \url{https://huggingface.co/datasets/SWE-bench/SWE-smith-trajectories}, 2025.
\newblock Dataset. Accessed: 2026-11-26.

\bibitem{qwen3-30b-instruct-2507}
{Qwen Team}.
\newblock ``{Qwen3-30B-A3B-Instruct-2507}''.
\newblock \url{https://huggingface.co/Qwen/Qwen3-30B-A3B-Instruct-2507}, 2025.
\newblock Model card. Accessed: 2026-11-26.

\bibitem{vllm-recipe-dsv41-flash}
{vLLM Team}.
\newblock ``{DeepSeek-V4.1-Flash} recipe''.
\newblock \url{https://recipes.vllm.ai/deepseek-ai/DeepSeek-V4.1-Flash}, 2026.
\newblock Accessed: 2026-11-24.

\bibitem{distserve}
Yinmin Zhong, Shengyu Liu, Junda Chen  et~al.
\newblock ``{DistServe}: Disaggregating prefill and decoding for
  goodput-optimized large language model serving''.
\newblock In {\em 18th USENIX Symposium on Operating Systems Design and
  Implementation (OSDI 24)}, pages 193--210. 2024.

\bibitem{pensieve}
Lingfan Yu, Jinkun Lin  and Jinyang Li.
\newblock ``Stateful large language model serving with {Pensieve}''.
\newblock In {\em Proceedings of the Twentieth European Conference on Computer
  Systems (EuroSys '25)}, pages 144--158. 2025.

\bibitem{trtllm-chunked-prefill}
Amr Elmeleegy, Nick Comly  and Sharan Chetlur.
\newblock ``Streamlining {AI} inference performance and deployment with {NVIDIA
  TensorRT-LLM} chunked prefill''.
\newblock NVIDIA Technical Blog,
  \url{https://developer.nvidia.com/blog/streamlining-ai-inference-performance-and-deployment-with-nvidia-tensorrt-llm-chunked-prefill/},
  November 2024.
\newblock Published November 15, 2024.

\bibitem{sarathi-serve}
Amey Agrawal, Nitin Kedia, Ashish Panwar  et~al.
\newblock ``Taming throughput-latency tradeoff in {LLM} inference with
  {Sarathi-Serve}''.
\newblock In {\em 18th USENIX Symposium on Operating Systems Design and
  Implementation (OSDI 24)}, pages 117--134. 2024.

\bibitem{deepinfer-deployment-qa}
{DeepSeek-AI}.
\newblock ``{DeepSeek V4.1 Flash} inference deployment {Q\&A}''.
\newblock DeepInfer documentation,
  \url{https://github.com/deepseek-ai/DeepInfer/blob/main/doc/inference_deployment_qa.md},
  2026.
\newblock Accessed: 2026-12-02.

\bibitem{vllm}
Woosuk Kwon, Zhuohan Li, Siyuan Zhuang  et~al.
\newblock ``Efficient memory management for large language model serving with
  {PagedAttention}''.
\newblock In {\em Proceedings of the ACM SIGOPS 29th Symposium on Operating
  Systems Principles}, 2023.

\bibitem{dynamo}
{NVIDIA}.
\newblock ``{NVIDIA Dynamo}''.
\newblock \url{https://github.com/ai-dynamo/dynamo}, 2026.
\newblock Accessed: 2026-11-26.

\bibitem{cuda-runtime-memory}
{NVIDIA}.
\newblock ``{CUDA} runtime {API}: Memory management''.
\newblock
  \url{https://docs.nvidia.com/cuda/archive/12.9.2/cuda-runtime-api/group__CUDART__MEMORY.html},
  2025.
\newblock Accessed: 2026-11-26.

\bibitem{qwen36-35b-fp8}
{Qwen Team}.
\newblock ``{Qwen3.6-35B-A3B-FP8}''.
\newblock \url{https://huggingface.co/Qwen/Qwen3.6-35B-A3B-FP8}, 2026.
\newblock Model card. Accessed: 2026-11-26.

\bibitem{qwen38-flash-next-fp8}
{Qwen Team}.
\newblock ``{Qwen3.8-Flash-Next-FP8}''.
\newblock \url{https://huggingface.co/Qwen/Qwen3.8-Flash-Next-FP8}, 2026.
\newblock Model card. Accessed: 2026-11-26.

\bibitem{tensorRT}
{NVIDIA}.
\newblock ``{TensorRT-LLM}''.
\newblock GitHub repository, \url{https://github.com/NVIDIA/TensorRT-LLM},
  2026.
\newblock Accessed: 2026-12-05.

\bibitem{belady1966}
L.~A. Belady.
\newblock ``A study of replacement algorithms for a virtual-storage computer''.
\newblock {\em IBM Systems Journal}, vol. 5, no. 2, 78--101, 1966.

\bibitem{flashgen}
Jinwoo Jeong  and Jeongseob Ahn.
\newblock ``Accelerating {LLM} serving for multi-turn dialogues with efficient
  resource management''.
\newblock In {\em Proceedings of the 30th ACM International Conference on
  Architectural Support for Programming Languages and Operating Systems, Volume
  2 (ASPLOS '25)}, pages 1--15. 2025.

\bibitem{cachegen}
Yuhan Liu, Hanchen Li, Yihua Cheng  et~al.
\newblock ``{CacheGen}: {KV} cache compression and streaming for fast large
  language model serving''.
\newblock In {\em Proceedings of the ACM SIGCOMM 2024 Conference}, pages
  38--56. 2024.

\bibitem{kvcodec}
Liang Mi, Weijun Wang, Jinghan Chen  et~al.
\newblock ``Efficient remote {KV} cache reuse with {GPU-native} video codec''.
\newblock In {\em Proceedings of the ACM SIGCOMM 2026 Conference}, pages
  30--45. 2026.

\bibitem{infinigen}
Wonbeom Lee, Jungi Lee, Junghwan Seo  and Jaewoong Sim.
\newblock ``{InfiniGen}: Efficient generative inference of large language
  models with dynamic {KV} cache management''.
\newblock In {\em 18th USENIX Symposium on Operating Systems Design and
  Implementation (OSDI 24)}, pages 155--172. 2024.

\bibitem{hisparse}
Zhiqiang Xie, Zhangheng Huang, Tingwei Huang  et~al.
\newblock ``{HiSparse}: Scaling sparse-attention decoding with hierarchical
  {KV} cache management''.
\newblock arXiv preprint arXiv:2608.07009, 2026.

\bibitem{echo}
Guangda Liu, Wenhao Chen, Chengwei Li  et~al.
\newblock ``{ECHO}: Efficient {KV} cache offloading with lossless prefetching
  for serving native sparse attention {LLMs}''.
\newblock In {\em 20th USENIX Symposium on Operating Systems Design and
  Implementation (OSDI 26)}, pages 17--37. 2026.

\bibitem{moe-lightning}
Shiyi Cao, Shu Liu, Tyler Griggs  et~al.
\newblock ``{MoE-Lightning}: High-throughput {MoE} inference on
  memory-constrained {GPUs}''.
\newblock In {\em Proceedings of the 30th ACM International Conference on
  Architectural Support for Programming Languages and Operating Systems, Volume
  1 (ASPLOS '25)}, pages 715--730. 2025.

\bibitem{fuselink}
Zhenghang Ren, Yuxuan Li, Zilong Wang  et~al.
\newblock ``Enabling efficient {GPU} communication over multiple {NICs} with
  {FuseLink}''.
\newblock In {\em 19th USENIX Symposium on Operating Systems Design and
  Implementation (OSDI 25)}, pages 91--108. 2025.

\bibitem{turbobus}
Xinyu Yang, Kaiqiang Xu  and Kai Chen.
\newblock ``{TurboBus}: Pooling {PCIe} bandwidth for {LLM} workloads via
  scale-up fabrics''.
\newblock In {\em Proceedings of the ACM SIGCOMM 2026 Conference}, pages
  60--73. 2026.

\bibitem{aqua}
Abhishek Vijaya~Kumar, Gianni Antichi  and Rachee Singh.
\newblock ``{Aqua}: Network-accelerated memory offloading for {LLMs} in
  scale-up {GPU} domains''.
\newblock In {\em Proceedings of the 30th ACM International Conference on
  Architectural Support for Programming Languages and Operating Systems, Volume
  2 (ASPLOS '25)}, pages 48--62. 2025.

\bibitem{memserve}
Cunchen Hu, Heyang Huang, Junhao Hu  et~al.
\newblock ``{MemServe}: Context caching for disaggregated {LLM} serving with
  elastic memory pool''.
\newblock arXiv preprint arXiv:2406.17565, 2024.
\newblock [Online]. Available: \url{https://arxiv.org/abs/2406.17565}.

\end{thebibliography}
\end{document}